\documentclass[12pt]{article}
\usepackage{graphicx}
\def\hybrid{\topmargin 0pt      \oddsidemargin 0pt
        \headheight 0pt \headsep 0pt
       \voffset-1cm
        \textwidth 6.25in       % A4 paper
       \textheight 9.5in       % A4 paper
        \marginparwidth 0.0in
        \parskip 5pt plus 1pt   \jot = 1.5ex}
\catcode`\@=11
\def\marginnote#1{}

\newcount\hour
\newcount\minute
\newtoks\amorpm
\hour=\time\divide\hour by60
\minute=\time{\multiply\hour by60 \global\advance\minute by-\hour}
\edef\standardtime{{\ifnum\hour<12 \global\amorpm={am}%
        \else\global\amorpm={pm}\advance\hour by-12 \fi
        \ifnum\hour=0 \hour=12 \fi
        \number\hour:\ifnum\minute<10 0\fi\number\minute\the\amorpm}}
\edef\militarytime{\number\hour:\ifnum\minute<10 0\fi\number\minute}

\def\draftlabel#1{{\@bsphack\if@filesw {\let\thepage\relax
   \xdef\@gtempa{\write\@auxout{\string
      \newlabel{#1}{{\@currentlabel}{\thepage}}}}}\@gtempa
   \if@nobreak \ifvmode\nobreak\fi\fi\fi\@esphack}
        \gdef\@eqnlabel{#1}}
\def\@eqnlabel{}
\def\@vacuum{}
\def\draftmarginnote#1{\marginpar{\raggedright\scriptsize\tt#1}}

\def\draftlabel#1{{\@bsphack\if@filesw {\let\thepage\relax
   \xdef\@gtempa{\write\@auxout{\string
      \newlabel{#1}{{\@currentlabel}{\thepage}}}}}\@gtempa
   \if@nobreak \ifvmode\nobreak\fi\fi\fi\@esphack}
        \gdef\@eqnlabel{#1}}
\def\@eqnlabel{}
\def\@vacuum{}
\def\draftmarginnote#1{\marginpar{\raggedright\scriptsize\tt#1}}

\def\draft{\oddsidemargin -.5truein
        \def\@oddfoot{\sl preliminary draft \hfil
        \rm\thepage\hfil\sl\today\quad\militarytime}
        \let\@evenfoot\@oddfoot \overfullrule 3pt
        \let\label=\draftlabel
        \let\marginnote=\draftmarginnote
   \def\@eqnnum{(\theequation)\rlap{\kern\marginparsep\tt\@eqnlabel}%
\global\let\@eqnlabel\@vacuum}  }

\def\numberbysection{\@addtoreset{equation}{section}
        \def\theequation{\thesection.\arabic{equation}}}

\def\underline#1{\relax\ifmmode\@@underline#1\else
        $\@@underline{\hbox{#1}}$\relax\fi}

\def\titlepage{\@restonecolfalse\if@twocolumn\@restonecoltrue\onecolumn
     \else \newpage \fi \thispagestyle{empty}\c@page\z@
        \def\thefootnote{\fnsymbol{footnote}} }

\def\endtitlepage{\if@restonecol\twocolumn \else  \fi
        \def\thefootnote{\arabic{footnote}}
        \setcounter{footnote}{0}}  %\c@footnote\z@ }
\relax

\numberbysection
\hybrid

\newfont{\Bbb}{msbm10 scaled 1\@ptsize00}
\newfont{\Bbbb}{msbm7 scaled 1\@ptsize00}
\newcommand{\CC}{\mbox{\Bbb C}}
\newcommand{\CCC}{\mbox{\Bbbb C}}

\newcommand{\DDD}{\raise-1pt\hbox{$\mbox{\Bbbb D}$}}
\newcommand{\HH}{\mbox{\Bbb H}}
\newcommand{\HHH}{\mbox{\Bbbb H}}

\newcommand{\RR}{\mbox{\Bbb R}}

\newcommand{\UUU}{\raise-1pt\hbox{$\mbox{\Bbbb U}$}}

\newcommand{\ZZ}{\mbox{\Bbb Z}}
\newcommand{\z}{\raise-1pt\hbox{$\mbox{\Bbbb Z}$}}

\newcommand{\sss}{\raise-1pt\hbox{$\mbox{\Bbbb S}$}}
\newcommand{\ccc}{\raise-1pt\hbox{$\mbox{\Bbbb C}$}}

\def\beq{\begin{equation}}
\def\eeq{\end{equation}}
\def\p{\partial}
\def\t{{\bf t}_{o}}

\newtheorem{theorem}{Theorem}[section]
\newtheorem{lemma}{Lemma}[section]
\newtheorem{lemma-definition}{Lemma-Definition}[section]
\newtheorem{corollary}{Corollary}[section]
\newtheorem{example}{Example}[section]
\newtheorem{remark}{Remark}[section]

\newtheorem{proposition}{Proposition}[section]

\def\square{\hfill
{\vrule height6pt width6pt depth1pt} \break \vspace{.01cm}}

\begin{document}

\begin{titlepage}

\title{Integrable hierarchies of BKP type, conformal maps and
inverse problem of potential theory}

\author{
A.~Zabrodin\thanks{
National Research University Higher School of Economics,
20 Myasnitskaya Ulitsa,
Moscow 101000, Russia; 
and
NRC ``Kurchatov institute'', Moscow, Russia;
e-mail: zabrodin@itep.ru}}

\date{December 2026}
\maketitle

\vspace{-7cm} \centerline{ \hfill ITEP-TH-41/26}\vspace{7cm}

\begin{abstract}

The known connection between 
integrable hierarchies of type A (Toda, KP) 
in the dispersionless limit and classical problems 
of complex analysis such as conformal mappings, 
boundary value problems, and the inverse problem 
of potential theory, is extended to
hierarchies of type B (large and small BKP).
If the 2D Toda hierarchy with zero dispersion
governs conformal mappings of 
simply connected domains of arbitrary shape 
in the complex plane 
onto the unit disk, then the BKP-type 
hierarchies are similarly related to mappings 
of domains that possess a certain symmetry with respect to reflections. Specifically, the 
large BKP hierarchy governs mappings 
of domains symmetric with respect to the real axis, 
and the small BKP does so for domains 
that are symmetric with respect 
to both real and imaginary axes.

\end{abstract}

\end{titlepage}

\vspace{5mm}

%

%\newpage
\tableofcontents

\vspace{5mm}

\section{Introduction}

Around 2000 it was discovered that integrable nonlinear differential
equations and their hierarchies are deeply related to
the theory of univalent functions and 
in particular to conformal maps of planar domains.
This observation was developed in two seemingly different but related 
directions. 

The historically first one is related to 
conformal maps of domains with curved slits. In the seminal 
papers \cite{GT1,GT2} it was shown that one-variable reductions of the 
Kadomtsev-Petviashvili (KP) hierarchy with zero dispersion 
are classified by solutions of the 
L\"owner differential equation which characterizes 
one-parametric families of conformal mappings
of domains with a growing slit onto a fixed reference domain 
\cite{L1923}--\cite{review}. Later
this important observation was extended to hierarchies of other types and other versions of the L\"owner equation \cite{Manas1}--\cite{ATZ21}.

Another one treats
equations of the dispersionless 
Toda hierarchy as governing equations for conformal maps
of planar simply connected domains with smooth 
boundary as functions of their harmonic
moments which are identified with the hierarchical times 
$t_k$, $\bar t_k$ \cite{MWWZ00,WZ00}. Somewhat later, the approach 
proposed in these works made it possible to make the hidden integrable structures of the Dirichlet boundary value problem 
in simply connected domains explicit 
\cite{KKMWZ,MWZ,Ztmf}.

Let us recall the main facts related to this story.
Given a simply-connected compact 
planar domain ${\sf D}\ni 0$ in the complex plane $\CC$ with a smooth 
boundary $\Gamma =\p {\sf D}$, one can 
define its harmonic moments
\beq\label{h1}
v_k = \frac{1}{\pi}\int_{{\sf D}}z^k d^2z,  \quad k\geq 1,
\eeq
where $d^2z \equiv dxdy$,
together with the complimentary moments of the exterior domain 
${\sf D}'=\CC \setminus ({\sf D}\cup \Gamma )$:
\beq\label{h2}
t_k=-\frac{1}{\pi k}\int_{\ccc \setminus {\sf D}}z^{-k}d^2z.
\eeq
The moments $t_k$ and $v_k$ ($k\geq 1$)
are in general complex numbers. 
We also denote
\beq\label{h3}
t_0=\frac{1}{\pi}\int_{\sf D}d^2 z = \frac{\mbox{Area of ${\sf D}$}}{\pi}
\eeq
which is a real number. The quantities 
$t_0$, ${\rm Re}\, t_k$, ${\rm Im} \,t_k$, $k\geq 1$,
serve as local coordinates
in the space of compact simply-connected domains with smooth boundary.
More precisely, the following statement holds true.

\begin{proposition}\label{proposition:coordinates1}
Let ${\sf D}(t)$ be a one-parametric deformation of a given 
compact domain ${\sf D}\ni 0$ (simply connected, with a smooth boundary) 
such that
${\sf D}(0)={\sf D}$. If $\p_t t_k=0$ in some
interval $t\in (-\epsilon , \epsilon )$ for all $k\geq 0$, then 
the deformation is trivial, i.e.,
${\sf D}(t)={\sf D}$ for all $t$ in this interval.
Moreover, for any small enough $\epsilon_n$ (with 
$\epsilon_0 \in \RR$, $\epsilon_n \in \CC$ for $n\geq 1$) there
is a deformation of ${\sf D}$ such that all moments $t_k$ with
$k\neq n$ are fixed while the $n$-th moment is $t_n +\epsilon_n$.
\end{proposition}

\noindent
For the proof see \cite{EVbook,KMZ}.
This statement provides an opportunity (which we will take advantage of)
to consider functionals of the domain as functions of the harmonic moments 
$t_k$, $\bar t_k$ and $t_0$. In particular, the interior
moments $v_k$ are functions of them.

The fundamentally new observation made in
\cite{MWWZ00,WZ00} is that the harmonic moments 
${\bf t}=\{t_1, t_2, t_3, \ldots \}$, 
$\bar {\bf t}=\{\bar t_1, \bar t_2, \bar t_3, \ldots \}$ 
can be identified with the two infinite sets of commuting 
flows of the 2D Toda integrable hierarchy with zero dispersion
(respectively ``positive'' and ``negative'' times),
while $t_0$ is its ``zeroth time''. Remarkably, all geometric
characteristics of the domain ${\sf D}$ (such as the holomorphic
function that provides its conformal equivalence with the unit
disk, the Green function of the Dirichlet boundary problem, etc)
are then dependent variables of the hierarchy, i.e. they, as
functions of the $t_k$'s, satisfy
the Toda partial differential equations.
Among other things, this approach can, in principle, 
provide a constructive solution to the inverse problem 
in potential theory and a constructive approach to the Riemann
mapping theorem. 

To explain what we mean by the inverse problem of potential theory,
we suppose, in the same setting as above, that the domain
${\sf D}$ is filled with a continuously
distributed background electric charge with uniform density.
As is proved in the potential theory, the 2D Coulomb (logarithmic) 
potential 
\beq\label{Phi0}
\Phi (z)=-\frac{2}{\pi}\int_{\sf D}\log |z-\zeta |\, d^2 \zeta
\eeq
generated by the charge, and its
first derivatives (components of the electric field)
are continuous functions at the boundary, i.e.,
$\Phi^{\rm int}(z) =\Phi^{\rm ext}(z)$, 
$\p_z \Phi^{\rm int}(z) =\p_z \Phi^{\rm ext}(z)$, $z\in \p {\sf D}$.
Here $\Phi^{\rm int}$, $\Phi^{\rm ext}$ 
is the function $\Phi$ restricted to
${\sf D}$ and ${\sf D'}$ respectively. 
The function $\Phi^{\rm ext}$ is harmonic everywhere
in ${\sf D'}$ but at infinity, where it has a logarithmic
singularity, while $\Phi^{\rm int}$ is
harmonic up to a term proportional to $|z|^2$.
Therefore, one can represent 
$\Phi^{\rm int}$ and $\Phi^{\rm ext}$  as Taylor series
(multipole expansions) in a neighborhood 
of $0$ and $\infty$
respectively. 
The coefficients of the multipole
expansions are harmonic moments of ${\sf D}$ and ${\sf D'}$.
The inverse problem of potential theory 
is to restore the shape of ${\sf D}$ given only one of the series, 
either $\Phi^{\rm int}$ or
$\Phi^{\rm ext}$. For definiteness, we assume that the
coefficients of $\Phi^{\rm int}$ and the area of ${\sf D}$
are given. Then the problem is considered solved if
\begin{itemize}
\item[a)] Coefficients $v_k$ of $\Phi^{\rm ext}$ 
are found from these data.
Indeed, if one knows {\it both} sets of coefficients,
the curve $\Gamma$ can be easily reconstructed: the series
\beq\label{S(z)}
S(z) =\sum_{k\geq 1} kt_k z^{k-1} + \frac{t_0}{z} +
\sum_{k\geq 1} v_k z^{-k-1}
\eeq
represents the Laurent series expansion of the {\it 
Schwarz function} $S(z)$ \cite{Davis} in terms of which the 
equation of the curve $\Gamma$ is written as $\bar z =S(z)$;
\item[] 
or
\item[b)] The conformal map $w(z)$ from ${\sf D'}$ onto exterior
of the unit circle is found.
\end{itemize}
For a review of inverse problems of potential theory
see, e.g., \cite{invpot} and references therein.
Some important results concerning uniqueness of solution to
inverse potential problems can be found in 
\cite{uniq1}-\cite{uniq3}.

A more precise formulation of this result 
requires substantial use of the concepts and methods 
of the theory of integrable hierarchies.
As is well known, this theory has 
at least two very differently looking but equivalent formulations.
One of them is the Lax-Sato approach, where the main object is
the Lax operator satisfying an infinite system of Lax equations.
Another one is the bilinear approach, where the main hero is 
{\it tau-function} which depends on all the hierarchical times and
serves as a universal solution to the hierarchy. Both approaches
have dispersionless versions. In this paper, we mostly use the latter
one. However, the tau-function itself does not have any 
dispersionless limit. Instead, its properly re-scaled logarithm
does make sense in this limit. It is called $F$-{\it function} and 
serves as a full-fledged limiting representative of the tau-function.
Like tau-function, it depends on all the hierarchical times. 
However, equations it satisfies are highly nonlinear, 
rather than bilinear.

In terms of the $F$-function, the main results of 
\cite{MWWZ00,WZ00,KKMWZ}
are as follows. 

\begin{theorem}(\cite{KKMWZ,MWZ})\label{theorem:F1}
Let $F$ be the following functional of the domain ${\sf D}$:
\beq\label{h5}
F=-\frac{1}{\pi^2}\int_{\sf D}\int_{\sf D} 
\log \Bigl |z^{-1}-\zeta^{-1}\Bigr |\, d^2z d^2\zeta
\eeq
regarded as a (real-valued) function 
of the moments ${\bf t}$, $\bar {\bf t}$ and $t_0$:
$F=F(t_0, {\bf t}, \bar {\bf t})$. 
Then:
\begin{itemize}
\item[i)]
The first partial derivatives 
of $F$ with respect to $t_k$'s and $\bar t_k$'s 
yield the complimentary moments $v_k$ and $\bar v_k$:
\beq\label{h6}
v_k=\frac{\p F}{\p t_k}, \qquad \bar v_k=
\frac{\p F}{\p \bar t_k}, \quad k\geq 1;
\eeq
\item[ii)]
The second mixed partial 
derivatives of $F$ provide full information 
about the conformal map $w(z)$ from ${\sf D}'=\CC \setminus {\sf D}$ 
to the exterior of the unit circle 
and the Green function $G(z,\zeta )$ 
of the Dirichlet boundary problem in 
${\sf D}'$. Namely,
\beq\label{h7}
\begin{array}{l}
w(z)=z\exp \Bigl (-\frac{1}{2}\p_{t_0}^2 F -\p_{t_0}D(z)F\Bigr ),
\\ \\
G(z, \zeta )=\log \Bigl |z^{-1}-\zeta^{-1}\Bigr |+\frac{1}{2}
{\cal D} (z) {\cal D} (\zeta )F,
\end{array}
\eeq
where
$
{\cal D} (z)=\p_{t_0}+D(z) +\bar D (\bar z)
$
and $D(z)$, $\bar D(\bar z)$ are the differential operators 
\beq\label{diff0}
D(z)=\sum_{k\geq 1}\frac{z^{-k}}{k}\, \p_{t_k},
\quad 
\bar D (\bar z)=\sum_{k\geq 1}\frac{\bar 
z^{-k}}{k}\, \p_{\bar t_k};
\eeq
\item[iii)]
The function $F(t_0, {\bf t}, \bar {\bf t})$ is the $F$-function
of the dispersionless 2D Toda hierarchy.
\end{itemize}
\end{theorem}

\noindent
The proof of this theorem, presented in \cite{KKMWZ,Ztmf}, 
is based on the application of a certain variational principle, 
which is very natural from a physical point of view, 
given the electrostatic analogy proposed there. 
In our current work, we use the same ideas, developing and 
generalizing this variational principle to other 
cases of interest in which, instead of Toda, 
Pfaff-type hierarchies (large and small BKP) arise.

\begin{remark}
Statement iii) of the theorem immediately follows from ii) and the 
well-known formula
\beq\label{h9}
G(z, \zeta )=\log \left |\frac{w(z)-w(\zeta )}{w(z)\overline{w(\zeta )}-1}\right |
\eeq
for the the Green function through the conformal 
map. Namely, plugging (\ref{h9}) into (\ref{h7}) and separating
holomorphic and antiholomorphic parts in both variables, 
we get the equations
\beq\label{h10}
\left \{ \begin{array}{rcl}
\displaystyle{
e^{-\frac{1}{2}\p_{t_0}^2 F +D(z)D(\zeta )F}} &=&
\displaystyle{
\frac{w(z)-w(\zeta )}{z-\zeta},}
\\ && \\
\displaystyle{
e^{-D(z)\bar D(\bar \zeta )F}}&=& \displaystyle{
1-\frac{1}{w(z)\overline{w(\zeta )}}}
\\ && \\
\displaystyle{
e^{-\frac{1}{2}\p_{t_0}^2 F +\bar D(\bar z)\bar D(\bar \zeta )F}} &=&
\displaystyle{
\frac{\overline{w(z)}-\overline{w(\zeta )}}{\bar z-\bar \zeta},}
\end{array} \right.
\eeq
which are equations of the Toda hierarchy with zero dispersion
in terms of the $F$-function \cite{TT95} (more precisely, here
we deal with its real form in which the ``negative'' times are
complex conjugate ``positive'' ones).
\end{remark}

Later, in 2009, an analogue of this theory 
related to the KP hierarchy was found in the work \cite{Z09}.
In this case one should consider some domains in the upper 
half plane which were called ``fat slits'' in \cite{Z09}. 
For them, analogues of harmonic moments $T_1, T_2, T_3, \ldots$
can be defined, 
which again serve as local coordinates 
in the space of such domains. Now all of them are real.
In this paper, we generalize this result 
to the general 
case of an arbitrary integration measure used to define the moments
(which is density of background charge in the electrostatic 
interpretation). In this way, a geometric description 
of all non-degenerate solutions to the hierarchy is achieved.

Along with the Toda and KP hierarchies (which are closely 
related to in\-fi\-ni\-te-di\-men\-si\-onal Lie algebras of type A),
their counterparts related to algebras of type B 
are also well known: these are BKP hierarchies, ``small'' and
``large''.
They are also called Pfaff-type hierarchies, 
since their soliton solutions are expressed through 
Pfaffians, rather than determinants, as in KP and Toda.
The question of whether their dispersionless versions 
have any applications in problems of complex analysis 
has been around for a long time.

In this paper, we provide a comprehensive answer to this question.
Namely, we show that 
\begin{itemize}
\item Equations of the dispersionless large BKP
hierarchy govern conformal maps
of domains {\it symmetric under reflection with respect to the 
real axis}. For brevity,
we call them RS domains;
\item Equations of the dispersionless small BKP
hierarchy govern conformal maps
of domains {\it symmetric under reflection with respect to the both
real and imaginary axes}. We call them doubly 
reflection-symmetric (DRS) domains.
\end{itemize}

It should be noted that 
some preliminary results in this direction were earlier obtained in
\cite{TZ22}, where another hierarchy, so-called constrained Toda
(C-Toda) in its dispersionless limit was discussed.
However, it should be borne in mind that in the 
dispersionless limit, the C-Toda and B-Toda (which is the same 
as the large BKP) become identical.
At the same time, that work primarily focused on 
conformal mappings of domains with cuts (slit domains) 
in connection with equations of the L\"owner type, 
while only some remarks were made regarding 
mappings of domains with smooth boundaries — 
remarks that still need to be clarified and made more precise
(which is what is done in this paper).

For RS domains,
the harmonic moments $v_k$, $t_k$ 
defined by (\ref{h1})--(\ref{h3}) are all real numbers. 
The converse
statement, i.e. if all the moments are real, then 
the domain is
symmetric, is also true.
It can be proved using the notion of the Schwarz function already
mentioned in (\ref{S(z)}).
The
Schwarz function $S(z)$ \cite{Davis} 
is a holomorphic function in a strip-like neighborhood
of the boundary $\Gamma$ 
of the domain such that $\bar z =S(z)$ if $z\in \Gamma$.
As equation (\ref{S(z)}) shows,
it is a generating function of the harmonic moments. 
Therefore, if all harmonic moments are real, 
$\bar z=S(z)$ implies $z=S(\bar z)$, which
means that complex conjugation preserves the boundary.

In accordance with Proposition \ref{proposition:coordinates1},
the real moments $t_0$, ${\bf t}=\{t_1, t_2, t_3, \ldots \}$ 
are local coordinates in the space of RS domains. 
The analog of Theorem \ref{theorem:F1} can be formulated as follows.

\begin{theorem}\label{theorem:F2}
Let the compact domain ${\sf D}$ from Theorem \ref{theorem:F1} 
be an RS domain and set 
$F^{\rm B}=\frac{1}{2}F$,
where $F$ is defined as in (\ref{h5}).
Then:
\begin{itemize}
\item[i)]
The first partial derivatives 
of $F^{\rm B}$ with respect to the $t_k$'s 
yield the complimentary moments $v_k$:
\beq\label{h6a}
v_k=\frac{\p F^{\rm B}}{\p t_k}, \quad k\geq 1;
\eeq
\item[ii)]
The symmetrized Green function $G^+(z, \zeta )=G(z, \zeta )+
G(z, \bar \zeta )$ of the Dirichlet boundary
problem in ${\sf D}'= \CC \setminus {\sf D}$ 
is given by
\beq\label{h7a}
\begin{array}{l}
G^+(z, \zeta )= G_0^+(z, \zeta )+
2({\rm Re}\,\nabla (z))({\rm Re}\, \nabla (\zeta ))F^{\rm B},
\end{array}
\eeq
where 
$$G_0^+(z, \zeta )=\log \Bigl |z^{-1}-\zeta^{-1}\Bigr |+
\log \Bigl |z^{-1}-\bar \zeta^{-1}\Bigr |
$$
and
$$
\nabla (z)=\p_{t_0}+D(z) =\p_{t_0}+\sum_{k\geq 1}\frac{z^{-k}}{k}\,
\p_{t_k};
$$
\item[iii)]
The function $F^{\rm B}(t_0, {\bf t})$ is the $F$-function
of the dispersionless large BKP hierarchy.
\end{itemize}
\end{theorem}

\begin{remark}
It is worth pointing out the significant difference 
in the statements of Theorem \ref{theorem:F1} and Theorem 
\ref{theorem:F2}. Theorem \ref{theorem:F1} applies to any 
domain, including, of course, RS domains.
However, this requires taking partial 
derivatives with respect to $t_k$ and $\bar t_k$,
which leads out of the class of RS domains.
To stay in this class, we need to use the vector fields
$\p_{t_k}+\p_{\bar t_k}$, which keep the moments real.
These are precisely the partial derivatives with respect to
the real moments $t_k$
that are involved in the formulation of Theorem \ref{theorem:F2}.
\end{remark}

A similar theorem is proved for doubly reflection-symmetric domains
(Theorem \ref{theorem:F3b} in Section 5) with antisymmetric
density of the background charge.  
In this case, instead of the KP hierarchy, the small
BKP hierarchy emerges.

The structure of the paper is as follows. 
Sections 2 and 3 are preparatory. In Section 2 we present,
in a compressed form,
the necessary notions and facts from the theory of 
integrable hierarchies (KP, large and small BKP) and their
dispersionless limits.
Section 3 provides a brief overview of the main 
information about conformal mappings, 
the Dirichlet boundary value problem for the 
Laplace operator, and its Green’s functions.
The most significant part of the article 
is sections 4 and 5 devoted to reflection-symmetric domains
(Section 4) and doubly reflection-symmetric domains (Section 5).
Section 4 is divided into two parts: 4.1 and 4.2. In Section 4.1
the potential theory for
symmetric domains with symmetric density of background charge
are considered ($\mbox{RS}^+$ domains), which is closely connected
with the dispersionless large BKP hierarchy.
In Section 4.2 an analogous theory is developed for 
symmetric domains with antisymmetric density of background charge,
which leads to the dispersionless KP hierarchy.
The final Section 6 provides a short 
summary of the basic formulas in a unified notation, 
as well as discusses possible directions for further work.

\section{KP, BKP and their dispersionless limits}

\subsection{KP}
\label{section:dKP}

The set of independent variables of the KP hierarchy 
is the infinite set of continuous
times ${\bf t}=\{t_1, t_2, t_3, \ldots \}$.
The bilinear equation for the tau-function $\tau^{\rm KP}({\bf t})$
has the form \cite{JM83}
\beq\label{kp1}
\frac{1}{2\pi i} \oint_{C_{\infty}} 
e^{\xi ({\bf t}-{\bf t}', z)}
\tau^{\rm KP} \Bigl ( {\bf t}-[z^{-1}]\Bigr )
\tau^{\rm KP} \Bigl ( {\bf t}'+[z^{-1}]\Bigr )=0
\eeq
which is valid for all ${\bf t}, {\bf t}'$.
Here and below we use the standard notation
\beq\label{xi}
\begin{array}{l}
\displaystyle{
\xi  ({\bf t},z)=\sum_{k \geq 1, \, {\rm odd}}
t_k z^k,}
\\ \\ 
{\bf t} \pm [z^{-1}] =\Bigl \{t_1 \pm z^{-1}, \,t_2
\pm \frac{1}{2} z^{-2}, \, 
t_3 \pm \frac{1}{3} z^{-3}, 
\ldots \, \Bigr \}.
\end{array}
\eeq

The dispersionless limit  
consists in re-defining the times as $t_k \to t_k/\hbar$, 
rewriting the equations for the tau-function
in terms of $$F^{\rm KP}({\bf t}, \hbar ) =
\hbar^2 \log \tau^{\rm KP} ({\bf t}/\hbar)$$
and letting $\hbar \to 0$ at the end. This results in an infinite
set of highly nonlinear partial differential equations for
$$
F^{\rm KP}({\bf t})
=\lim_{\hbar \to 0}\Bigl (\hbar^2 \log \tau^{\rm KP} ({\bf t}/\hbar)
\Bigr ).
$$
The dispersionless limit means essentially neglecting higher derivatives
in soliton equations. There is a big literature on different aspects 
of the dispersionless limit, see, e.g., the review \cite{TT95}.

Without dwelling on the procedure of transition 
from the general equation (\ref{kp1}) 
to the equations of the dispersionless limit (all the details can be
found in \cite{SZ26}), we present only the result here.
For a compact formulation of the result, 
it proves useful to introduce the differential operator
\beq\label{diff}
D(z)=\sum_{k\geq 1}\frac{z^{-k}}{k}\, \p_{t_k}.
\eeq
The simplest non-trivial equation is obtained from (\ref{kp1})
after the ``Miwa substitution'' ${\bf t}-{\bf t '}=
[z_1^{-1}]+[z_2^{-1}]$,
where $a,b \in \CC$. Its dispersionless limit is the functional relation
\beq\label{kp6}
e^{\nabla (z_1)\nabla (z_2)F^{\rm KP}}=
\frac{p(z_1)-p(z_2)}{z_1-z_2}
\eeq
valid for all $z_1,z_2 \in \CC$, 
where
\beq\label{kp6a}
p(z)=z-D(z)\p_{t_1}F^{\rm KP}.
\eeq

\begin{proposition}(\cite{SZ26})
Equation (\ref{kp6}) 
is equivalent to the whole dispersionless 
KP hierarchy.
\end{proposition} 

We assume that the series (\ref{kp6a}) converges in some 
neighborhood of $\infty$ and defines there a regular 
analytic function $p(z)-z$ vanishing at $\infty$. 
Let $z(p)$ be the inverse function of $p(z)$: $z(p(z))=z$. It is 
represented by a series
$$
z(p)=p+\sum_{k\geq 1}a_k p^{-k}.
$$
Equation (\ref{kp6}) can be reformulated as evolution 
equations for $z(p)$ in the times $t_k$.

\begin{proposition}(\cite{TT95,ATZ21})\label{proposition:Lax-kp}
The function $z(p)$ satisfies the following Lax type equations:
\beq\label{Lax1}
\p_{t_k}z(p)=\Bigl \{ A_k(p), z(p)\Bigr \}_p , \quad
A_k(p)=\Bigl (z^k(p)\Bigr )_{\geq 0},
\eeq
where $\Bigl (z^k(p)\Bigr )_{\geq 0}$ is the 
polynomial part of the Laurent series 
$z^k(p)$ and the Poisson bracket is defined as
\beq\label{P1}
\bigl \{ f, g\bigr \}_p = \frac{\p f}{\p t_1}\, \frac{\p g}{\p p}-
\frac{\p g}{\p t_1}\, \frac{\p f}{\p p}.
\eeq
\end{proposition}

\noindent
{\it Proof.} 
Let us take logarithms of both sides of (\ref{kp6}),
and differentiate with respect to $t_1$. 
Using (\ref{kp6a}), we get:
\beq\label{aa6}
D(z_2)p(z_1)=-\, \frac{\p_{t_1}p(z_1)-\p_{t_1}p(z_2)}{p(z_1)-p(z_2)}.
\eeq
In order to transform equation (\ref{aa6})
to the required form, we introduce the polynomials 
$A_k(p)$ by the expansion
\beq\label{aa13}
-\log \frac{p(z)-p}{z} = \sum_{k\geq 1} \frac{z^{-k}}{k}\, A_k(p).
\eeq
They are called Faber polynomials \cite{Duren}. 
For example, $A_1(p)=p$. It is not difficult to see that
\beq\label{aa14}
A_k(p)=\Bigl (z^k(p)\Bigr )_{\geq 0}.
\eeq
Indeed, let $z_1$ be the pre-image of the point 
$p$ under the map $p(z)$, then we can write:
$$
\log \Bigl (p(z)-p\Bigr )=\log \frac{p(z)-p(z_1)}{z-z_1}+\log (z-z_1)
$$
$$
=\, \log \frac{p(z)-p(z_1)}{z-z_1}+\log z -\sum_{k\geq 1}\frac{z^{-k}}{k}\, z_1^k.
$$
Using the fact that $\displaystyle{\Bigl (
\log \frac{p(z)-p(z_1)}{z-z_1}\Bigr )_{\geq 0}=0}$
and comparing with (\ref{aa13}), we get (\ref{aa14}).

Now, using the relations
\beq\label{a14a}
\p_{t_k}p(z)=-\, \frac{\p_{t_k}z(p)}{\p_p z(p)}
\eeq
between the partial derivatives, and, as a consequence,
$
\p_p z(p) D(z_1)p(z)=-D(z_1) z(p)
$
(the derivatives in the r.h.s. are taken at constant $p$),
we can rewrite (\ref{aa6}) in the form
$$
\p_p z(p) D(z_1)p(z)=-D(z_1) z(p)=
\frac{\p_{t_1}z(p) +\p_{t_1}p(z_1) \p_p z(p)}{p(z_1)-p(z)}.
$$
After simple transformations this equation can be written as
\beq\label{aa17}
D(z_1)z(p)=\Bigl \{ z(p), \, \log (p(z_1)-p)\Bigr \}_p
\eeq
with the Poisson bracket (\ref{P1}).
Expanding (\ref{aa17}) in powers of $z_1$ and taking into account
(\ref{aa13}), we obtain the hierarchy of Lax equations
(\ref{Lax1}).
\square

\subsection{Large BKP}
\label{section:dLargeBKP}

The large BKP hierarchy was introduced in \cite{KL98} under the name
``charged BKP''. Later, the authors of \cite{OST12,OST16}
suggested to call it ``large BKP'' as opposed to 
the ``neutral'' (or ``small'') BKP (see also \cite{vLO15,book}).
Recently it was rediscovered in 
\cite{KZ22,PZ23} as a subhierarchy of
the 2D Toda lattice \cite{UenoTakasaki}
and called there the Toda lattice of type B (B-Toda).
As such, it can be regarded as a natural integrable discretization of the
small BKP hierarchy. 

The set of independent variables of the hierarchy 
is the infinite set of continuous
times
${\bf t}=\{t_1, t_2, t_3, \ldots \}$ and the discrete
variable $n\in \ZZ$. 
The bilinear equation for the tau-function $\tau^{\rm B} (n, {\bf t})$
has the form
\beq\label{L1}
\begin{array}{ll}
&\displaystyle{
\frac{1}{2\pi i} \oint_{C_{\infty}} \frac{dz}{z^2}\, 
z^{n-n'} e^{\xi ({\bf t}-{\bf t}', z)}
\tau^{\rm B} \Bigl ( n-1, {\bf t}-[z^{-1}]\Bigr )
\tau^{\rm B} \Bigl ( n'+1, {\bf t}'+[z^{-1}]\Bigr )}
\\ &\\
+& \displaystyle{
\frac{1}{2\pi i} \oint_{C_{\infty}} \frac{dz}{z^2}\, 
z^{n'-n} e^{-\xi ({\bf t}-{\bf t}', z)}
\tau^{\rm B} \Bigl ( n+1, {\bf t}+[z^{-1}]\Bigr )
\tau^{\rm B} \Bigl ( n'-1, {\bf t}'-[z^{-1}]\Bigr )}
\\ &\\
=& \frac{1}{2} \Bigl (1-(-1)^{n-n'}\Bigr )
\tau^{\rm B} (n, {\bf t})\tau^{\rm B} (n', {\bf t}'),
\end{array}
\eeq
which is valid for all $n, n'$, ${\bf t}, {\bf t}'$.

This hierarchy admits more than one dispersionless versions.
The simplest one, which is of our concern here, was first 
studied in \cite{Z24a} (where the equivalent B-Toda hierarchy
was dealt with).

The dispersionless limit  
consists in re-defining the times as $t_k \to t_k/\hbar$, 
$n\to t_0/\hbar$, rewriting the equations for the tau-function
in terms of $$F^{\rm B}(t_0, {\bf t}, \hbar ) =
\hbar^2 \log \tau^{\rm B} (t_0/\hbar , {\bf t}/\hbar)$$
and letting $\hbar \to 0$ at the end. This results in an infinite
set of highly nonlinear partial differential equations for
$$
F^{\rm B}(t_0, {\bf t})
=\lim_{\hbar \to 0}\Bigl (\hbar^2 \log \tau^{\rm B} 
(t_0/\hbar ,{\bf t}/\hbar)
\Bigr ).
$$
For a compact formulation of the result, 
it proves useful to introduce, along with $D(z)$ 
(\ref{diff}), the differential operator
\beq\label{diff1}
\nabla (z)=\p_{t_0}+\sum_{k\geq 1}\frac{z^{-k}}{k}\, \p_{t_k} \, = \,
\p_{t_0} +D(z).
\eeq
The simplest non-trivial equation is obtained from (\ref{L1})
after the ``Miwa substitution'' ${\bf t}-{\bf t '}=[a^{-1}]+[b^{-1}]$.
Its dispersionless limit is the functional relation
\beq\label{L6}
(a^{-1}-b^{-1})e^{\nabla (a)\nabla (b)F^{\rm B}}\Bigl (
1-(ab)^{-1}e^{\nabla (a)\p_{t_0}F^{\rm B} +\nabla (b)
\p_{t_0} F^{\rm B}}\Bigr )=
a^{-1}e^{\nabla (a)\p_{t_0}F^{\rm B}}-b^{-1}e^{\nabla (b)\p_{t_0}
F^{\rm B}}
\eeq
which is valid for all $a,b \in \CC$. 

\begin{proposition}(\cite{SZ26})
Equation (\ref{L6}) 
is equivalent to the whole dispersionless large 
BKP hierarchy.
\end{proposition} 

\noindent
Equation (\ref{L6}) 
contains infinitely many partial differential 
equations for the $F$-function. They are 
obtained by equating coefficients at all monomials 
on the left- and right-hand sides after expanding 
them in a series in inverse powers of $a,b \to \infty$.
The simplest one is
\beq\label{L7}
F^{\rm B}_{02}-2F^{\rm B}_{11}-(F^{\rm B}_{01})^2 +2e^{2F^{\rm B}_{00}}=0,
\eeq
where we denote $F^{\rm B}_{mn}\equiv \p_{t_m}\p_{t_n}F^{\rm B}$. 

In terms of the function
\beq\label{L8}
w(z)=z^{}e^{-\nabla (z)\p_{t_0}F^{\rm B}}
\eeq
equation (\ref{L6}) can be written in a more suggestive form
\beq\label{L6a}
(a^{-1}-b^{-1})e^{\nabla (a)\nabla (b)F^{\rm B}}=
\frac{w(a)-w(b)}{1-w(a)w(b)}.
\eeq
It is precisely in this form that it appears in 
the context of the theory of conformal mappings.
As we shall see,
the function $w(z)$ performs conformal mapping of a 
domain with a certain symmetry onto exterior of the unit disk.
Note the definition (\ref{L8}) of the function $w(z)$ is contained
in (\ref{L6a}) in the limit $b\to \infty$.

The dynamical variables are coefficients $a_k$ of the expansion
\beq\label{w1}
w(z)=\frac{z}{r}+\sum_{k\geq 0}a_k z^{-k}, \quad z\to \infty .
\eeq
In \cite{SZ26} it was shown that 
instead of $w(z)$, it is useful to pass to 
a new function, $u(z)$, related to $w$ by the 
equation\footnote{The function $w(z)$ here is what was $w^{-1}(z)$
in \cite{SZ26}.}
\beq\label{w2}
w(z)=\coth u(z).
\eeq
The function $u(z)$ is normalized by the condition $u(\infty )=0$,
and its expansion near $\infty$ has the form
\beq\label{u1}
u(z)=\frac{c_1}{z} +\frac{c_2}{z^2} +\ldots , \quad z\to \infty .
\eeq
The coefficients $c_i$ depend on all the times and can be 
regarded as new dynamical variables. In this parametrization,
equation (\ref{L6a}) acquires the form
\beq\label{L6b}
(a^{-1}-b^{-1})e^{\nabla (a)\nabla (b)F^{\rm B}}=
\tanh \Bigl (u(a)-u(b)\Bigr ).
\eeq

We assume that the series $\nabla (z)\p_{t_0}F^{\rm B}$
in (\ref{L8}) converges in some 
neighborhood of $\infty$ and defines there a regular 
analytic function. 
Let $z(w)$ be the inverse function of $w(z)$. It is 
represented by a series
$$
z(w)=rw +\sum_{k\geq 0}b_k w^{-k}.
$$
Equation (\ref{L6a}) can be reformulated as evolution 
equations for $z(w)$ in the times $t_k$. The analog of
Proposition \ref{proposition:Lax-kp} is as follows.

\begin{proposition}(\cite{TZ22})\label{proposition:Lax-Bkp}
The function $z(w)$ satisfies the following Lax type equations:
\beq\label{Lax1B}
\begin{array}{l}
\p_{t_k}z(p)=\Bigl \{ B_k(w)\! -\! B_k(w^{-1}), \, z(w)\Bigr \}_w , \quad
B_k(w)=\Bigl (z^k(w)\Bigr )_{> 0} +\frac{1}{2}
\Bigl (z^k(w)\Bigr )_{0}
\end{array}
\eeq
where $\Bigl (z^k(w)\Bigr )_{> 0}$ is the 
polynomial part of the Laurent series 
$z^k(w)$ without the constant term
 $\Bigl (z^k(w)\Bigr )_{0}$,
and the Poisson bracket is defined as
\beq\label{P1B}
\bigl \{ f, g\bigr \}_w = w \frac{\p f}{\p w}\, \frac{\p g}{\p t_0}-
w \frac{\p g}{\p w}\, \frac{\p f}{\p t_0}.
\eeq
\end{proposition}

\noindent
The detailed proof (which is similar to that of Proposition
\ref{proposition:Lax-kp}) can be found in \cite{TZ22}.

\subsection{Small BKP}
\label{section:dsmallBKP}

The small BKP hierarchy was introduced in 
\cite{JM83} and further studied in \cite{DJKM82}-\cite{Z21}. 
The independent variables are
$
\t =\{t_1, t_3, t_5, \ldots \},
$
i.e., $\t $ means the set of
times with odd indices.
The tau-function of the small BKP hierarchy,
$\tau^{\rm b} (\t )$, satisfies the integral bilinear equation 
\beq\label{BB1}
\frac{1}{2\pi i}\oint_{C_{\infty}}\, \frac{dz}{z}\,
e^{\xi_{o} (\t -\t ',z)}
\tau^{\rm b} \Bigl (\t -2[z^{-1}]_{o}\Bigr )
\tau^{\rm b} \Bigl (\t ' +2[z^{-1}]_{o}\Bigr )=
\tau^{\rm b} (\t )\tau^{\rm b} (\t ')
\eeq
valid for all $\t , \, \t '$. We use the 
following notation:
\beq\label{xio}
\begin{array}{l}
\displaystyle{
\xi _{o} (\t ,z)=\sum_{k \geq 1, \, {\rm odd}}
t_k z^k,}
\\ \\ 
\t \pm 2[z^{-1}]_{o} =\Bigl \{t_1 \pm 2z^{-1}, \,
t_3 \pm \frac{2}{3} z^{-3}, \, t_5 \pm \frac{2}{5} z^{-5},
\ldots \, \Bigr \}.
\end{array}
\eeq

The dispersionless limit was considered in
\cite{Takasaki93}--\cite{CT06}.
To present the result, we introduce the BKP
version of the differential operator (\ref{diff}):
\beq\label{db1}
D^{o}(z)=\sum_{k\geq 1, \, {\rm odd}}
\frac{z^{-k}}{k} \, \p_{t_k}=\textstyle{\frac{1}{2}}
\Bigl (D(z)-D(-z)\Bigr ).
\eeq
The limiting procedure is basically the same as for the large BKP 
(see \cite{SZ26} for details). Let us denote the corresponding
$F$-function as $F^{\rm b}(\t )$.
The result in a suggestive form, similar to (\ref{L6a}), 
can be written as
\beq\label{db4}
\frac{a-b}{a+b}\, \, e^{4D^{o}(a)D^{o}(b)F^{\rm b}}=
\frac{p(a)-p(b)}{p(a)+p(b)},
\eeq
where
\beq\label{db3}
p(z)=z-2D^{o}(z)\p_{t_1}F^{\rm b}.
\eeq
It is this form that appears in 
the context of the theory of conformal mappings.
As we shall see,
the odd function $p(z)$ performs conformal mapping of a 
domain with a certain symmetry onto the upper half-plane.

\begin{proposition}(\cite{SZ26})
Equation (\ref{db4}) 
is equivalent to the whole dispersionless small 
BKP hierarchy.
\end{proposition}

%%%%%%%%%%%%%%%%%%%%%%%%%%%%%%%%%%%%%%%
%%%%%%%%%%%%%%%%%%%%%%%%%%%%%%%%%5

Let $z(p)$ be the inverse function of $p(z)$: $z(p(z))=z$. 
Like $p(z)$, it is an odd function: $z(-p)=-z(p)$.
The small BKP analog of Proposition \ref{proposition:Lax-kp}
sounds as follows.

\begin{proposition}(\cite{ATZ21})\label{proposition:Lax-bkp}
The odd function $z(p)$ satisfies the Lax type equations
\beq\label{Lax1a}
\p_{t_k}z(p)=\Bigl \{ A_k(p), z(p)\Bigr \}_p , \quad
A_k(p)=\Bigl (z^k(p)\Bigr )_{\geq 0}, \quad k\in 2\ZZ_+ +1,
\eeq
with the Faber polynomials $A_k$ and the Poisson bracket
defined as in Proposition \ref{proposition:Lax-kp}.
\end{proposition}

\noindent
The proof is similar to that of Proposition \ref{proposition:Lax-kp}.
We only mention that the analogues of equations (\ref{aa13}) and
(\ref{aa17}) are
\beq\label{bkp9a}
\log \frac{p(z)+p}{p(z)-p}=2\! 
\sum_{k\geq 1, \, {\rm odd}} \frac{z^{-k}}{k}\, A_k(p), 
\eeq
\beq\label{bkp9}
2D^{o}(z_1)z(p)=\left \{ z(p), 
\, \log \frac{p(z_1)-p}{p(z_1)+p}\right \}.
\eeq

To conclude this section, 
we comment on how equation (\ref{db4}) for the small dBKP is
related to the analogous equation for the dKP. 
There is a well known relation between KP and small BKP tau-functions:
the latter is square root of the former, in which one should 
put $t_{2k}=0$ for all $k\geq 1$ and restrict oneself by 
a class of KP-solutions that satisfy certain conditions 
(for details see, e.g,
\cite{Z21} and \cite{KZ21}). In the dispersionless limit 
these conditions for the dKP $F$-function
$F^{\rm KP}({\bf t})$ are as follows:
\beq\label{db6}
\p_{t_{2k}}F^{\rm KP}({\bf t})
\Bigr |_{\, {\bf t}_{\rm e}=0}=0,
\quad \mbox{for all $k\geq 1$ and all times $\t \subset {\bf t}$}.
\eeq
Here ${\bf t}_{\rm e}={\bf t}\setminus \t$ 
is the set of all times
$t_2, t_4, t_6, \ldots $ with even indices. To avoid a misunderstanding,
we emphasize that these conditions in no way 
mean that the function $F^{\rm KP}$ 
is independent of the ``even'' times:
for example, second order derivatives $\p_{t_{2k}}^2 F^{\rm KP}$ 
and higher ones may be
non-zero. If these conditions are satisfied, the relation
between the $F$-functions is as follows:
\beq\label{db7}
F^{\rm KP}(t_1, 0, t_3, 0, t_5, 0, \ldots )=2
F^{\rm b}(t_1, t_3, t_5, \ldots ).
\eeq
Therefore,
$
D(z)F^{\rm KP}=2D^{o}(z)F^{\rm b}
$, so
$$
p(z)=z-D(z)\p_{t_1}F^{\rm KP}=z-2D^{o}(z)\p_{t_1}F^{\rm b}.
$$
Note that for this class of solutions the function $p(z)$ 
is odd: $p(-z)=-p(z)$.
Moreover, we have
\beq\label{kp12b}
D(a)\Bigl (D(b)-D(-b)\Bigr )F^{\rm KP}=4D^{o}(a)D^{o}(b)F^{\rm b}.
\eeq
Recall that the equation for $F^{\rm KP}$ is
\beq\label{kp12}
(a_1-a_2)e^{D(a_1)D(a_2)F^{\rm KP}}=p(a_1)-p(a_2).
\eeq
Let us write down 
two copies of equation (\ref{kp12}) with $a_1=a$:
one for 
$a_2=b$, another for $a_2=-b$:
\beq\label{kp12a}
\begin{array}{l}
(a-b)e^{D(a)D(b)F^{\rm KP}} =p(a)-p(b),
\\ \\
(a+b)e^{D(a)D(-b)F^{\rm KP}} =p(a)+p(b)
\end{array}
\eeq
and divide one by another. Using (\ref{kp12b}), 
we get 
equation (\ref{db4}).

\section{Green functions and conformal maps}

Let ${\sf D}\subset \CC$ be a compact simply connected domain 
in the complex plane with a smooth boundary $\Gamma =\p {\sf D}$ and
let $G(z,\zeta )$ be the standard Green function of the Dirichlet
boundary problem in its exterior ${\sf D'}=\CC \setminus {\sf D}$.
The Green function is harmonic in ${\sf D'}$
with respect to both
variables except at $z=\zeta$, where it has a logarithmic
singularity $G(z,\zeta )=\log |z-\zeta |+\ldots$ and equals zero
when either $z$ or $\zeta$ lies on the boundary of ${\sf D}$.
The Green function solves the Dirichlet boundary
value problem: the formula
\beq\label{G1}
f^H(z)=-\, \frac{1}{2\pi}\oint_{\p {\sf D}} 
f(\xi )\p_{n_{\xi}} G(z, \xi )
|d\xi |
\eeq
harmonically extends the function $f(\xi )$ from the contour
$\Gamma$ to its exterior. Here and below, $\p_n$ is the normal
derivative at the boundary, with the normal vector being directed
to the exterior of ${\sf D}$.

Let $w(z)$ be a conformal mapping function from 
${\sf D'}$ to the exterior
of the unit circle. The Green function is expressed through it 
by the well known Poisson formula
\beq\label{Green1}
G(z, \zeta )=\log \left | 
\frac{w(z)-w(\zeta )}{1-w(z)\overline{w(\zeta )}}\right |.
\eeq
The right-hand side of (\ref{Green1})
does not depend on normalization of the conformal mapping
function. However, 
for definiteness we assume that it is normalized
by the conditions $w(\infty )=\infty$ and $w'(\infty )=
1/r \in \RR_+$. The real positive number $r$ is called 
the (external) conformal radius of ${\sf D}$.

\begin{figure}[t]
   \centering
        \includegraphics[angle=-00,scale=1.1]{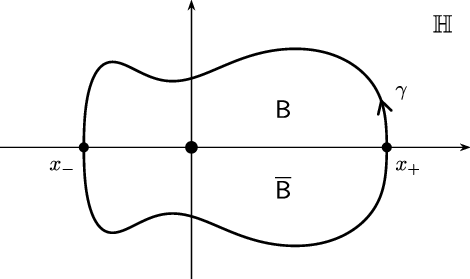}
        \caption{\it A reflection-symmetric (RS) domain
        ${\sf D}={\sf B}\cup {\sf \bar B}$.}
    \label{figure:RSdomain}
\end{figure}

Let ${\sf D}$ be an RS domain (Fig. \ref{figure:RSdomain}). 
Its part in the
upper half-plane $\HH$ is hereafter denoted as ${\sf B}$:
${\sf D}={\sf B}\cup {\sf \bar B}$,
where the domain ${\sf \bar B}$ 
is obtained from ${\sf B}$ by complex conjugation $z\mapsto \bar z$.
Denote ${\sf B'}=\HH \setminus {\sf B}$. Let $x_- < x_+$ be the 
two intersection points of $\Gamma =\p {\sf D}$ with the real line.
The contour $\Gamma$ consists of two complex conjugated parts:
$\Gamma =\gamma \cup \bar \gamma$, where 
$\gamma =\Gamma \cap \HH$ is the 
non-closed oriented contour from $x_+$ to $x_-$ in the upper
half-plane.

For RS domains,
$w(\bar z)=\overline{w(z)}$ and $G(\bar z, \bar \zeta )=G(z, \zeta )$.
The Poisson formula can be written as 
\beq\label{Green1a}
G(z, \zeta )=\log \left | 
\frac{w(z)-w(\zeta )}{\vphantom{\displaystyle{\frac{a}{a}} }
1-w(z)w(\bar \zeta )}\right |.
\eeq 
Let us call a function $f(z)$ {\it symmetric} (respectively, 
{\it antisymmetric}) if $f(z)=f(\bar z)$ (respectively, 
$f(z)=-f(\bar z)$). It is natural to introduce symmetric 
and anisymmetric Green functions such that $G^{\pm}(z, \zeta )=
\pm G^{\pm}(z, \bar \zeta )$:
\beq\label{Green2}
G^{\pm}(z, \zeta )=G(z, \zeta )\pm G(z, \bar \zeta ).
\eeq
Obviously, $G^{\pm}(z, \zeta )=G^{\pm}(\zeta, z)$ and
$G^-(x, z)=0$ for real $x$. 
The following simple lemma will be useful in what follows.

\begin{lemma}\label{lemma:poisson}
The Poisson formula (\ref{G1}) for symmetric and antisymmetric
functions $f^{\pm}$ is written in the form
\beq\label{Green3}
(f^{\pm})^H (z)=-\frac{1}{2\pi}\int_{\gamma}
f^{\pm}(\xi ) 
\p_{n_{\xi}} G^{\pm}(z, \xi )|d\xi |.
\eeq
\end{lemma}

\noindent
The proof is obvious.

\begin{figure}[t]
   \centering
        \includegraphics[angle=-00,scale=1.0]{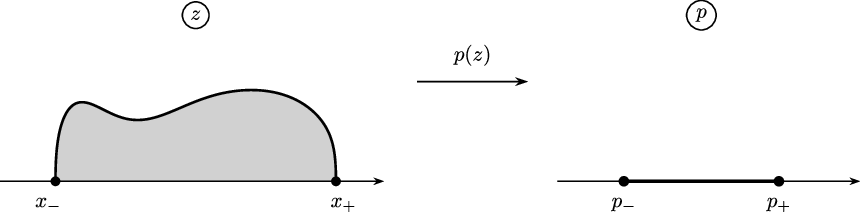}
        \caption{\it The conformal map $p(z)$.}
    \label{figure:conformalmap}
\end{figure}

At last, let us present the expressions for the 
symmetric and antisymmetric Green functions in terms of 
the conformal mapping. The symmetric Green function reads
\beq\label{Green4}
G^+(z, \zeta )=\log \left |
\frac{w(z)-w(\zeta )}{1-w(z)w(\vphantom{\displaystyle{\frac{a}{a}}}\zeta )}
\right |+\log \left |
\frac{w(z)-w(\bar \zeta )}{1-w(z)w(
\vphantom{\displaystyle{\frac{a}{a}}}\bar \zeta )}
\right |.
\eeq
The antisymmetric Green function $G^-$ acquires the most instructive
form in terms of the conformal map $p(z)$ from the domain
${\sf B'}=\HH \setminus {\sf B}$ onto the upper half-plane $\HH$.
We normalize it by the condition that the expansion of
$p(z)$ in a Laurent
series at infinity is of the form
\beq\label{G40}
p(z)=z + \frac{u_1}{z}+\sum_{k\geq 2}u_k z^{-k},
\quad z \to \infty
\eeq
with real coefficients $u_k$ (the ``hydrodynamic'' normalization), 
then
\beq\label{p(z)}
p(z)=r\Bigl (w(z)+w^{-1}(z)\Bigr )+a,
\eeq
where $r$ is the external conformal radius 
of ${\sf D}$ and $a$ is some real constant. 
Assuming this normalization,
the map is unique. The upper part of the boundary, $\gamma$,
is mapped to a segment of the real axis $[p_{-} , \, p_{+} ]$,
while the rays of the real axis outside ${\sf B}$ are mapped
to the real rays $[-\infty , \, p_{-} ]$ and
$[p_{+} , \, \infty ]$ (Fig. \ref{figure:conformalmap}). 
The coefficients $u_k$
are all real numbers.
The first coefficient, $u_1$, is called {\it the capacity}
of ${\sf B}$. It is known to be positive.

According to the Schwarz symmetry principle, 
the function $p(z)$ can be
analytically continued to the lower half-plane. It maps 
the domain ${\sf D'}$ onto the complement to some segment
of the real line, i.e., to the complex plane with a cut on 
the real line.
It is easy to see that
\beq\label{Green5}
G^-(z, \zeta )=\log \left |\frac{p(z)-
p(\zeta )}{p(z)-p(\vphantom{\displaystyle{\frac{a}{a}}}\bar \zeta )}
\right |.
\eeq
This function can be naturally called the Green function of the
Dirichlet problem in the domain ${\sf B'}$. It vanishes on its
boundary, i.e., $G^-(z, \zeta )=0$ if
any one of its arguments lie on the line
$\p {\sf B'}=\Bigl (\RR \setminus [x_- , x_+]\Bigr )\cup \gamma$.
Note also the following explicit formula for the Poisson kernel
$\p_n G^- (a,z)$ through the
conformal map $p(z)$:
\beq\label{G43}
\p_n G^- (a,z)=-2\, 
\frac{{\rm Im } \, p(a)\, |p'(z)|}{|p(z)-p(a)|^2}\,,
\quad z\in \gamma ,
\eeq
which straightforwardly follows from (\ref{Green5}).
In particular, $\p_n {\rm Im} \, p(z)=|p'(z)|$.

Let $z(p)$ be the inverse function to the $p(z)$.
It maps the upper half-plane onto the domain ${\sf B'}$.

\begin{proposition}
The expansion of the antisymmetric Green function
$G^- (a,z)$ as $a\to \infty$ is
\beq\label{G5}
G^- (a,z)=2 \sum_{k\geq 1}\frac{1}{k}\, {\rm Im}\, (a^{-k})\,
{\rm Im}\, (A_k (p(z)))\,.
\eeq
Here $A_k (p)=\Bigl (z^k (p)\Bigr )_{\geq 0}$ 
are Faber polynomials of $p(z)$ defined 
by (\ref{aa13}).
\end{proposition}

\noindent
{\it Proof.}
Fixing a point $z_1 \in \HH \setminus {\sf B}$, we
have
$$
\sum_{k\geq 1} \frac{z_{1}^{-k}}{k}\, A_k(p)=
\sum_{k\geq 1}\frac{\Bigl (z^k(p)\Bigr )_{\geq 0}}{kz^k (p_1)}
=-\left [ \log \left (1-\frac{z(p)}{z(p_1)}\right )\right ]_{\geq 0}
$$
where $p_1=p(z_1)$. To separate the non-negative part, we write
$$
\log \left (1-\frac{z(p)}{z(p_1)}\right )=\log
\frac{p_1-p}{z(p_1)}+\log \frac{z(p_1)-z(p)}{p_1-p}
$$
and notice that the expansion of the first (second)
term contains only non-negative (respectively,
negative) powers of $p$.
Therefore,
$$
\sum_{k\geq 1}\frac{z_{1}^{-k}}{k}\, A_k(p)=
-\log \Bigl (p(z_1)-p\Bigr )+
\log z_1,
$$
which coincides with (\ref{aa13}).
\square

\noindent
One can see that
$
A_k (p(z))=z^k + O(z^{-1})$ as $z\to \infty$, 
and the function $A_k (p(z))-z^k$ is analytic in $\CC \setminus {\sf D}$.

\section{RS domains}
\label{section:RS1}

Like in \cite{Ztmf}, here we deal with the inverse problem of
potential theory in a more general setting. Namely, in general
density of the background charge in ${\sf D}$ can be not 
necessarily uniform but be given by a real-analytic
function $\sigma (z)>0$. More precisely, we suppose 
that the function $\sigma (z)$
is defined in the whole complex plane 
and is fixed once and for all
while the shape of the domain may vary (i.e., the background charge
has density $\sigma (z)$ inside ${\sf D}$ and 0 outside).
The inverse potential problem is posed in the same
way as before. The moments, however, are now defined with
respect to the density $\sigma$. In the sequel we refer to
this problem as generalized inverse problem of potential theory. 

In this section we show how dispersionless hierarchies 
of the KP and BKP type ``solve'' this problem for RS domains
in the way similar to how
the dispersionless Toda lattice does this for domains without
any symmetries.
In fact there are two different approaches: one is related 
to large BKP and another to KP. They differ by symmetry properties
of the background charge: it is symmetric in the former case
($\sigma (\bar z)=\sigma (z)$) and antisymmetric in the latter
($\sigma (\bar z)=-\sigma (z)$). 
In the both cases one deals with RS domains. 
To distinguish between them, domains with symmetric (antisymmetric)
background charge will be called $\mbox{RS}^+$ and $\mbox{RS}^-$
respectively.
 
\subsection{$\mbox{RS}^+$ and large BKP}
\label{section:RS+}

\subsubsection{Electrostatic interpretation}

Let us move on to more precise formulations and specification
to the case of RS domains ${\sf D}={\sf B}\cup {\sf \bar B}$.
For the purpose of an easier comparison 
of what follows with the results of the next subsection, 
we will, as a rule, 
work in the upper half-plane, i.e., we will deal with 
the domain ${\sf B}$ and its boundary $\gamma$ lying in $\HH$.

As it was already mentioned, the RS domain
${\sf D}$ is filled with a background electric charge.
We will consider not necessarily 
uniform charge distributions such that
density of the charge
is characterized by a real analytic function $\sigma (z)>0$.
For RS domains it is natural to require that the charge density
is somehow consistent with the reflection symmetry.
There are two possibilities: 
$\sigma (\bar z)=\sigma (z)$ and $\sigma (\bar z)=-\sigma (z)$.
In the first (second) 
case we will refer to the domain as $\mbox{RS}^+$ ($\mbox{RS}^-$) 
domain. These two cases can be 
depicted schematically in a picture as follows:
\beq\label{two}
\mbox{RS}^+ :\;
\mbox{
\begin{tabular}{ccc}
$\phantom{aa}$ & $\sigma (z)$ & $\phantom{aa}$ \\[12pt]
\hline
\\ [-3pt]
$\phantom{aa}$ & $\sigma (\bar z)$ & $\phantom{aa}$ \\
\end{tabular}
}, \qquad \;\;
\mbox{RS}^- :\;
\mbox{
\begin{tabular}{ccc}
$\phantom{aa}$ & $\phantom{-}\sigma (z)$ & $\phantom{aa}$ \\[12pt]
\hline
\\ [-3pt]
$\phantom{aa}$ & $-\sigma (\bar z)$ & $\phantom{aa}$ \\
\end{tabular}
}
\eeq
Here, in subsection \ref{section:RS+}, we 
consider the case $\mbox{RS}^+$. The other case
will be discussed in Section \ref{section:RS-}.

Dealing with $\mbox{RS}^+$,
we assume that the function $\sigma$ is defined all over the
complex plane, the charge density being
equal to $-\sigma$
inside ${\sf D}$ and 0 outside.
So, the total charge is $-Q$, where
\beq\label{Q}
Q=\int_{\sf D}\sigma (z) \, d^2 z.
\eeq
With a fixed function $\sigma$,
the 2D electrostatic potential generated
by the domain is a functional of its shape.
In addition, we assume that a neutralizing point-like 
charge $+Q$ is placed 
at the origin. This charge creates electric field with the
potential
\beq\label{phi0}
\varphi_0(z)=\frac{2Q}{\pi} \log |z|.
\eeq
Formally, this means that the function
$\sigma$ is to be modified as $\sigma (z)\to
\sigma (z)-Q \delta^{(2)}(z)$, where $\delta^{(2)}(z)$ is the
2D delta-function concentrated at 0. In this subsection, 
by the background charge we understand the $\sigma$-charge
together with the neutralizing point-like charge at the origin.

The potential $\Phi$ created by the 
above-mentioned charge distribution,
obeys the Poisson equation
\beq\label{a1}    
- \p_{z}\p_{\bar z}\Phi(z,\bar z)   =\left \{
\begin{array}{ll} 
\sigma (z)  & \mbox{if $z\in {\sf D}\setminus \{0\}$}  
\\ & \\
\,\, 0&  \mbox{if  $z \in {\sf D'}$}
\end{array} \right.
\eeq
and is given by the following integral:
\beq
\label{a2}
\Phi (z)=-\, \frac{2}{\pi}\int_{\sf D}
\log|z^{-1}-\zeta^{-1} | \, \sigma (\zeta ) \, d^2 \zeta =
-\, \frac{2}{\pi}\int_{\sf B}G_0^+ (z, \zeta )
 \, \sigma (\zeta ) \, d^2 \zeta ,
\eeq
where $G_0^+ (z, \zeta )= \log|z^{-1}-\zeta^{-1} |+
\log|z^{-1}-\bar \zeta^{-1} |$.
By virtue of the symmetry, $\Phi (\bar z)=\Phi (z)$.

In ${\sf D'}$, the potential is a harmonic function
represented by the series
\beq\label{a3}\Phi^{\rm ext}(z) =2v_0 +
\sum_{k\geq 1}\frac{1}{k}(z^{-k} +\bar z^{-k})v_k,
\eeq
where
\beq\label{a4}
\begin{array}{l}
\displaystyle{
v_k=\frac{1}{\pi}\int_{\sf D} z^k \, \sigma (z) \, d^2 z 
\, =\, 
\frac{2}{\pi}\, {\rm Re}\! \int_{\sf B}z^k \, \sigma (z) \, d^2 z ,
 }
\\ \\
\displaystyle{
v_0=\frac{1}{\pi}\int_{\sf D}  \log |z| \, \sigma (z) \, d^2 z
\, =\, 
\frac{2}{\pi}\, {\rm Re}\! \int_{\sf B} \, \log |z| \,
\sigma (z) \, d^2 z 
}
\end{array}
\eeq
are harmonic moments of
the interior domain ${\sf D}$
with respect to the density $\sigma$.

In ${\sf D}$, the potential is represented
by a series $\Phi^{\rm int}(z)$ which
has both harmonic and non-harmonic terms.
The latter are due to the background charge.
We denote the non-harmonic part by $-U(z)$.
The function $U$ obeys the Poisson equation
$\p_z \p_{\bar z} U(z)=\sigma (z)$ and is
fixed by the condition
that its expansion around $0$ does not contain harmonic terms.
(For example, if $\sigma (z)=1$ then $U(z)=|z|^2$.)
Note that for RS domains the function $U$ is symmetric: 
$U(\bar z)=U(z)$.

\begin{proposition}\label{proposition:tk1}
The expansion of $\Phi^{\rm int} (z)$ 
has the form
\beq\label{a6}
\Phi^{\rm int}(z)= - U(z)+ 2t_0 \log |z| + 
\sum_{k\geq 1}t_k (z^k +\bar z^{k}),
\eeq
where
\beq\label{a6a}
\begin{array}{l}
\displaystyle{
t_0 = \frac{1}{\pi}\int_{\sf D} \sigma (z)\, 
d^2 z \, =\, \frac{Q}{\pi},}
\\ \\
\displaystyle{
t_k = \frac{1}{2\pi i k}\oint_{\Gamma} z^{-k} \p_z U(z) \,dz
\, = \, 
\frac{1}{\pi k}\, {\rm Im}\! \int_{\gamma} z^{-k} \p_z U(z) \,dz ,
\;\;\; k\geq 1}.
\end{array}
\eeq
\end{proposition}

\noindent
{\it Proof.} 
It is enough to show that the expansion of $\p_z \Phi^{\rm int}(z)$
has the form
\beq\label{pPhi}
\p_z \Phi^{\rm int}(z)=-\p_z U(z)+\frac{t_0}{z}+\sum_{k\geq 1}
kt_k z^{k-1}
\eeq
with the coefficients $t_k$ given by (\ref{a6a}). Differentiating
(\ref{a2}), we have:
$$
\p_z \Phi^{\rm int}(z)=\frac{t_0}{z}+\frac{1}{\pi}\int_{\sf D}
\frac{\sigma (\zeta )d^2\zeta}{\zeta -z}.
$$
The next step is to apply the Green formula in the form
\beq\label{Greenformula}
\frac{1}{2\pi i}\oint_{\p {\sf D}}f(\zeta )d\zeta =
\frac{1}{\pi}\int_{\sf D}\p_{\bar \zeta}f(\zeta )\, d^2 \zeta .
\eeq
Choosing the function $f$ to be $\displaystyle{f(\zeta )=
\frac{\p_{\zeta}U(\zeta )}{\zeta -z}}$ and taking into account
that $$\displaystyle{\p_{\bar \zeta}\Bigl (\frac{1}{\zeta -z}\Bigr )}
=\pi \delta^{(2)}(\zeta -z),$$
we get:
$$
\frac{1}{\pi}\int_{\sf D}
\frac{\sigma (\zeta )d^2\zeta}{\zeta -z}=-\p_z U(z)+
\frac{1}{2\pi i}\oint_{\p {\sf D}} 
\frac{\p_{\zeta}U(\zeta )d\zeta}{\zeta -z}
$$
In the second term, we can expand $\displaystyle{\frac{1}{\zeta -z}=\
\sum_{k\geq 1}z^{k-1}\zeta^{-k}}$ to get
$$
\p_z \Phi^{\rm int}(z)=-\p_z U(z)+\frac{t_0}{z}+\frac{1}{2\pi i}
\sum_{k\geq 1}z^{k-1}\oint_{\p {\sf D}}\zeta^{-k}\p_{\zeta}U(\zeta )
d\zeta
$$
which is (\ref{pPhi}) with the $t_k$'s given by (\ref{a6a}).
\square

\begin{corollary}\label{corollary:tk1}
The following equivalent integral representation for the $t_k$'s
with $k\geq 1$ holds true:
\beq\label{a71a}
t_k = -\frac{1}{\pi k} 
\int_{{\sf D}_R \setminus {\sf D}}\!
z^{-k}  \sigma (z)\, d^2 z + C_k.
\eeq
Here ${\sf D}_R ={\sf B}_R \cup {\sf \bar B}_R$ 
is a disk 
centered at the origin, with a radius $R$ so large 
that the entire domain ${\sf D}$ lies entirely inside it, and 
$C_k\in \RR$ are some constants that do not depend on the shape
of ${\sf D}$.
\end{corollary}

\noindent
{\it Proof.}
To see this, one should use the same Green formula (\ref{Greenformula})
with the same function $f$ but applied for the domain 
${\sf D}_R \setminus {\sf D}$, so that $\oint_{\p ({\sf D}_R \setminus
{\sf D})} =\oint_{\p {\sf D}_R }-\oint_{\p {\sf D} }$:
$$
\frac{1}{2\pi i}\oint_{\p {\sf D}} 
\frac{\p_{\zeta}U(\zeta )d\zeta}{\zeta -z}=-\frac{1}{\pi}
\int_{{\sf D}_R \setminus {\sf D}} 
\frac{\sigma (\zeta )d^2 \zeta}{\zeta -z}+
\frac{1}{2\pi i}\oint_{\p {\sf D}_R} 
\frac{\p_{\zeta}U(\zeta )d\zeta}{\zeta -z}.
$$
The second integral does not depend on the shape of ${\sf D}$.
The expansion of the first one gives (\ref{a71a}). 
\square

\begin{remark}\label{remark:moments1}
Equations (\ref{a71a}) for the $t_k$'s can be rewritten in the form
\beq\label{a71}
t_k = -\frac{2}{\pi k} \, {\rm Re}\!
\int_{{\sf B}_R \setminus {\sf B}}\!
z^{-k}  \sigma (z)\, d^2 z + C_k,
\eeq
in which they are explicitly real.
According to these integral representations, they 
should be understood, in some sense, as
moments of the exterior. 
The constants $C_k$ are actually irrelevant since 
in what follows only  
increments of the moments caused 
by changing the shape of ${\sf D}$ are essential.
\end{remark}

\begin{remark}
The complimentary moments $v_k$ have
a contour integral representation similar
to (\ref{a6a}):
\beq\label{a8}
v_k = \frac{1}{2\pi i}\oint_{\Gamma} z^{k} \p_z U(z) \,dz,
\;\;\; k\geq 1.
\eeq
\end{remark}

The generalized inverse problem of potential theory is to find
the curve $\Gamma$ given the function $\sigma$ and
one of the functions $\Phi^{\rm int}$ or $\Phi^{\rm ext}$,
i.e., one of the sets of moments.
As independent variables, 
we will choose $t_0$ and the
(real) coefficients $t_k$ of the
multipole expansion of $\Phi$ around the origin. Under certain
conditions, which we do not discuss here, they uniquely determine
the curve, at least if the deformed curve to be
described by the $t_k$'s is close enough to a fixed given curve.
One such condition, specific for the case of non-uniform
density of the background charge, is worth mentioning.
For the problem to be well-posed,
one should require that $\sigma (z)\neq 0$
at any point of the curve $\Gamma$. (Otherwise
a small deformation of the curve around the zero
of $\sigma$ does not result, at least in the first
order, in the variation of $\Phi$.) To avoid this 
``bad'' situation,
one may assume, for simplicity, that $\sigma (z)>0$ everywhere
in the plane.

Our aim is to prove the following theorem that generalizes
Theorem \ref{theorem:F2}.

\begin{theorem}\label{theorem:F2a}
Let a compact simply-connected 
RS domain ${\sf D}={\sf B}\cup {\sf \bar B}$ be filled 
with the background charge with
density $-\sigma$ such that $\sigma (z)=\sigma (\bar z)$.
Introduce the functional
\beq\label{Fb}
F^{\rm B}\, = -\, \frac{1}{\pi^2}
\int_{\sf B} \!\!\int_{\sf B} \!
G_0^{+}(z, \zeta ) \sigma (z)\sigma (\zeta )\,
d^2 z  d^2 \zeta ,
\eeq
where 
\beq\label{G0+}
G_0^+(z, \zeta )=\log \Bigl |z^{-1}-\zeta^{-1}\Bigr |+
\log \Bigl |z^{-1}-\bar \zeta^{-1}\Bigr |.
\eeq
Regarded as a function of the harmonic moments $t_k$ 
defined by (\ref{a6a}), 
$F^{\rm B}=F^{\rm B}(t_0, {\bf t})$, this functional 
obeys the following properties:
\begin{itemize}
\item[i)]
The first partial derivatives 
of $F^{\rm B}$ with respect to the $t_k$'s 
yield the complimentary moments $v_k$:
\beq\label{h6b}
v_k=\frac{\p F^{\rm B}}{\p t_k}, \quad k\geq 0;
\eeq
\item[ii)]
The symmetric Green function $G^+(z, \zeta )=G(z, \zeta )+
G(z, \bar \zeta )$ of the Dirichlet boundary value
problem in ${\sf D}'= \CC \setminus {\sf D}$ 
is given by
\beq\label{h7b}
\begin{array}{l}
G^+(z, \zeta )= G_0^+(z, \zeta )+
2\nabla^+(z)\nabla^+(\zeta )F^{\rm B},
\end{array}
\eeq
where
$$
\nabla^+ (z)=\frac{1}{2}\Bigl (\nabla (z)+\nabla (\bar z)\Bigr )=
{\rm Re}\, \nabla (z);
$$
\item[iii)]
The function $F^{\rm B}(t_0, {\bf t})$ is the $F$-function
of the dispersionless large BKP hierarchy.
\end{itemize}
\end{theorem}

\noindent
This theorem is proved
in the rest of this section.

\subsubsection{The variational principle}
\label{subsection:var1}

We start with an electrostatic analogy and a
related variational principle which turns out to be 
very instructive.
 
Consider a charge with a density $\rho (z)$ distributed,
in general, over the entire plane. For brevity, 
we will call it the $\rho$-charge. 
This charge is in the field created by the background charge
in ${\sf D}$, i.e.,
in the potential $\Phi$ (\ref{a2})
generated by the background charge.
In order for this whole system of charges 
to be globally electrically neutral, we assume that the total
$\rho$-charge is zero:
$$
\int \rho (z)\, d^2 z =0.
$$
Under this assumption, the electrostatic energy functional of 
the $\rho$-charge is
\beq\label{var1}
{\cal E}[\rho ]=-\frac{1}{\pi^2}
\int_{\CCC}\! \int_{\CCC}  \log|z\! - \! \zeta |\, \rho(z)
\rho(\zeta ) \, d^2 z \,d^2 \zeta  \,-\, 
\frac{1}{\pi}\int_{\CCC} \! \Bigl (\Phi(z) +\varphi_0(z)\Bigr ) 
\rho(z) \,
d^2 z
\eeq
($\varphi_0$ is given by (\ref{phi0})).
The integrals here are taken over the entire plane.
The first term is the 2D
``Coulomb'' self-interaction 
energy of the $\rho$-charge 
while the second one is the energy
of its interaction with the background charge.
It is easy to see that the right-hand side of (\ref{var1})
can be written in the form
\beq\label{var2}
{\cal E}[\rho ]=-\frac{1}{\pi^2}
\int_{\CCC}\! \int_{\CCC}  \log|z^{-1}\! -\! \zeta^{-1}|\, \rho(z)
\rho(\zeta ) \, d^2 z \,d^2 \zeta  \,-\, 
\frac{1}{\pi}\int_{\CCC}\! \Phi(z) \rho(z) \,
d^2 z.
\eeq

The above applies to the general case, 
in which no symmetries are assumed. 
In the case of ``mirror symmetry'' with respect 
to the real axis, we can impose the condition $\rho (\bar z)=\rho (z)$
from the very beginning. Taking into account the symmetry, we can
rewrite the energy functional in the form
\beq\label{var2a}
{\cal E}^+[\rho ]=-\frac{2}{\pi^2}
\int_{\HHH}\! \int_{\HHH}  
G_0^+(z, \zeta )\, \rho(z)
\rho(\zeta ) \, d^2 z \,d^2 \zeta  \,-\, 
\frac{2}{\pi}\int_{\HHH}\! \Phi(z) \rho(z) \,
d^2 z,
\eeq
which we will use below. The notation ${\cal E}^+$ for the 
energy reminds us that we are dealing with the $\mbox{RS}^+$ case.

Clearly, the distribution of the
$\rho$-charge completely 
neutralizing the background char\-ge at any point
of the plane provides minimum to the energy functional.
Denote the density of this distribution by $\rho_0$:
$\rho_0(z)=\sigma (z) -Q\delta^{(2)}(z)$.
At the minimum, the functional is equal to the electrostatic
energy $E_0$ (with the sign minus) 
of the self-interaction of the background charge inside
${\sf D}$: $\mbox{min} \, {\cal E}^+[\rho ]={\cal E}^+[\rho_0 ]\equiv 
E^+_0$,
where
\beq\label{E0+}
E_0^+=\frac{2}{\pi^2}
\int_{\sf B} \!\int_{\sf B} \!
G_0^+(z, \zeta ) \sigma (z)\sigma (\zeta )\, 
d^2 z  d^2 \zeta .
\eeq

Let us find derivatives of $E_0^+$ with respect to the $t_k$'s.
This can be done in different ways.
One of them would be to take the derivative
of (\ref{E0+}) directly. In doing so, one should
somehow take into account the contribution coming from
an infinitesimal change of the domain under the
variation of $t_k$. To avoid this problem, we
use the same argument as in the case
$\sigma =1$ (see \cite{KKMWZ}). Namely,
instead of taking the derivative of (\ref{E0+}) directly,
we can differentiate
$E_0^+$ represented as ${\cal E}^+[\rho ]$
in the form (\ref{var2a}) taken at $\rho =\rho_0$.
There are contributions of two kinds: one from the explicit
$t_k$-dependence of $\Phi$ and another from
the implicit $t_k$-dependence of $\rho_0$:
\beq\label{var3}
\left. \frac{\p E_0^+}{\p t_k} =
\,\frac{\p {\cal E}^+[\rho ]}{\p t_k}\right |_{\rho =\rho_0}=
\left.
-\frac{2}{\pi}\int_{\sf B}\!\! \p_{t_k}
 \Phi^{\rm int}(z)\, \sigma (z) \,d^2 z 
+\,\int_{\HHH} \! 
\frac{\delta {\cal E}^+[\rho ]}{\delta
\rho (z)}\right |_{\rho =\rho_0}
\!\!\!\!
\frac{\delta \rho_0 (z)}{\delta t_k}\, d^2 z\,
\eeq
Since we are at the minimum, the
variational derivative in the second term is zero,
and this term does not contribute. So, plugging 
$\Phi^{\rm int}$ in the form (\ref{a6}) into (\ref{var3}), we get
\beq\label{Evk}\begin{array}{l}
\displaystyle{
\frac{\p E_0^+}{\p t_k}=-\frac{4}{\pi}\, {\rm Re}\!
\int_{\sf B}z^k \sigma (z) d^2 z
=-2v_k,
\quad k\geq 1,}
\\ \\
\displaystyle{
\frac{\p E_0^+}{\p t_0}=-\frac{4}{\pi}\int_{\sf B}
\log |z|\sigma (z) d^2 z =-2v_0.}
\end{array}
\eeq
Set
\beq\label{FB}
\begin{array}{ll}
F^{\rm B}=-\frac{1}{2}E_0^+ = &\displaystyle{-\frac{1}{\pi^2}
\int_{\sf B} \!\int_{\sf B} \!
G_0^+(z, \zeta ) \sigma (z)\sigma (\zeta )\, 
d^2 z  d^2 \zeta }
\\ & \\
&\displaystyle{=\frac{1}{2\pi}\int_{\sf B}\Phi (z)\sigma (z)d^2 z,}
\end{array}
\eeq
then we have
\beq\label{Fvk}
v_k=\frac{\p F^{\rm B}}{\p t_k}, \quad k\geq 0.
\eeq
This proves 
assertion ${\rm i})$ of Theorem
\ref{theorem:F2a}.

\subsubsection{Laplacian deformations}

In order to prove assertion ${\rm ii})$, we  
need some technique that was used in the works \cite{Ztmf,KMZ,Z13}.

We will describe small deformations of an RS domain ${\sf D}$ 
by infinitesimal 
normal displacements $\delta n(\xi )$ at any point $\xi \in \p {\sf D}$
($\delta n>0$ for displacements to the exterior). We assume that
$\delta n(\xi )$ is a continuous real-valued 
function on the boundary
$\Gamma =\p {\sf D}$ such that $\delta n(\bar \xi )=\delta n (\xi )$.
In particular, consider the class of deformations $\delta_a^+$
(where $a\in {\sf B'}$) defined using the symmetric
Green function (\ref{Green2}) as follows:
\beq\label{def1}
\delta_a^+n (\xi )=-\, \frac{\epsilon}{2\sigma (\xi )}
\, \p_{n_{\xi}}G^+(a, \xi ), \quad \xi \in \Gamma , \; \epsilon \to 0.
\eeq

\begin{remark}
Since $\p_{n_{\xi}}G(a, \xi )<0$ for all
$a \in {\sf D'}$, $\xi \in \Gamma$, it is also true that
$\p_{n_{\xi}}G^+(a, \xi )<0$ for all
$a \in {\sf D'}$, $\xi \in \Gamma$, so $\delta_a^+n (\xi )>0$
for positive $\epsilon$.
\end{remark}

\begin{remark}
We call deformations of the type $\delta_a^+$ {\it Laplacian
deformations} because they are closely connected with the 
class of growth processes known as Laplacian growth
(see, e.g. \cite{EVbook,RMP,book1,MWPT}). 
The name is due to the fact that the boundary 
of the domain moves along the gradient of 
a harmonic function during deformation. In (\ref{def1}) this
function is $G^+(a,z)$ which in a strip-like neighborhood 
of the boundary is harmonic, as a function of $z$.
In the physical interpretation, its logarithmic 
singularity at the point $a$ means that there 
is a pump at that point, pumping viscous fluid out of the 
domain ${\sf D'}$.
\end{remark}

To implement the effect of these deformations 
on functionals, we introduce the following differential operators
(vector fields in the space of RS domains):
\beq\label{nablas1}
\begin{array}{l}
\displaystyle{
\nabla (z)=\p_{t_0}+\sum_{k\geq 1}\frac{z^{-k}}{k}\, \p_{t_k}},
\\ \\
\nabla^+ (z)=\frac{1}{2}\Bigl (\nabla (z)+\nabla (\bar z)\Bigr )
=
\displaystyle{\p_{t_0}+\sum_{k\geq 1}\frac{1}{2k}\Bigl (z^{-k}+
\bar z^{-k}\Bigr )\p_{t_k}.}
\end{array}
\eeq

\begin{lemma}\label{lemma:lemma1}
Let ${\cal A}$ be a functional in the space of RS domains
regarded as a function of the moments $t_k$, then for any
$z\in {\sf B'}$ it holds:
\beq\label{def2}
\delta_z^+{\cal A}=2\epsilon \nabla^+ (z){\cal A}.
\eeq
\end{lemma}

\noindent
{\it Proof.} From (\ref{a71}) we can find variations of the moments
for any $\delta n$:
\beq\label{def3}
\begin{array}{l}
\displaystyle{
\delta t_0=\frac{2}{\pi}\oint_{\gamma}\sigma (\xi )
\delta n (\xi )|d\xi |},
\\ \\
\displaystyle{
\delta t_k=\frac{2}{\pi k}
{\rm Re} 
\oint_{\gamma}\xi^{-k}\sigma (\xi )\delta n (\xi )|d\xi |}.
\end{array}
\eeq
For the variations $\delta_z^+$ these formulas give:
\beq\label{def3a}
\begin{array}{l}
\displaystyle{
\delta_z^+ t_0=-
\frac{\epsilon}{\pi}\int_{\gamma}
\p_{n_{\xi}} G^+(z, \xi )|d\xi |} =2\epsilon,
\\ \\
\displaystyle{
\delta_z^+ t_k=-\frac{\epsilon}{\pi k}
{\rm Re} 
\int_{\gamma}\xi^{-k}\p_{n_{\xi}} G^+(z, \xi ) |d\xi |=
\frac{2\epsilon}{k}\, {\rm Re} (z^{-k})},
\end{array}
\eeq
where we have used the Poisson formula (\ref{Green3}). 
Now we can write:
$$
\delta_z^+{\cal A}=\sum_{k\geq 0}\frac{\p {\cal A}}{\p t_k}\delta_z^+ t_k
=2\epsilon \left (
\frac{\p {\cal A}}{\p t_0}+\sum_{k\geq 1}\frac{1}{k}{\rm Re}(z^{-k})
\frac{\p {\cal A}}{\p t_k}\right )
=2\epsilon \nabla^+ (z){\cal A}.
$$
\square

\begin{lemma}\label{lemma:lemma2}
Let ${\cal X}$ be a functional of the form
$\displaystyle{
{\cal X}=\int_{\sf B}X(\zeta )\sigma (\zeta )d^2\zeta}$ with
$X(z)=X(\bar z)$,
then 
\beq\label{X1}
\nabla^+(z) {\cal X}=\frac{\pi}{2} X^{H}(z),
\eeq
where $X^H$ is the harmonic continuation of $X$ from the
boundary of ${\sf D}$ to its exterior.
\end{lemma}

\noindent
{\it Proof.}
We have, using the Poisson formula (\ref{Green3}):
$$
\delta_z^+ {\cal X}=\int_{\gamma}X(\zeta )\sigma (\zeta )
\delta_z^+n(\zeta )|d\zeta |=-\frac{\epsilon}{2}
\int_{\gamma}X(\zeta )\p_{n_{\zeta}}G^+(z, \zeta )|d\zeta |
=\epsilon \pi X^H(z).
$$
The relation (\ref{X1}) then follows from Lemma \ref{lemma:lemma1}.
\square

As a simple example of how this works, let us find $\nabla^+(z)F^{\rm B}$.
To this end, represent $F^{\rm B}$ as
$$
F^{\rm B}=\frac{1}{2\pi}\int_{\sf B} \Phi (\zeta )\sigma (\zeta )d^2\zeta .
$$
Lemma \ref{lemma:lemma2} is not yet directly applicable
because $\Phi (\zeta )$ under the integral depends on the domain.
Taking this into account, we can write:
\beq\label{d}
\delta_z^+ F^{\rm B} = \frac{\epsilon}{2} \Phi^H (z) +
\frac{1}{2\pi}\int_{\sf B} \delta_z^+
\Phi (\zeta )\sigma (\zeta )d^2\zeta .
\eeq
Note that $\Phi (z)$ is harmonic in ${\sf B'}$, so 
$\Phi^H (z)=\Phi (z)$.
Next, writing $\Phi (\zeta )$ as
\beq\label{d3}
\Phi (\zeta )=-\frac{2}{\pi}\int_{\sf B} G_0^+(\zeta , \xi )
\sigma (\xi )d^2 \xi ,
\eeq
where $G_0^+(\zeta , \xi )$ is given by (\ref{G0+}), we can apply
Lemma \ref{lemma:lemma2} to find:
$$
\delta_z^+ \Phi (\zeta )=-2\epsilon G_0^+(z, \zeta ).
$$
Here it is taken into account that for $\zeta \in {\sf D}$
the function $G_0^+(z, \zeta )$, as a function of $z$, is 
already harmonic in ${\sf D'}$ as written. 
Therefore, the second term in (\ref{d}) is the same as the
first one and we get $\delta_z^+ F^{\rm B} = \epsilon \Phi (z)$.
By Lemma \ref{lemma:lemma1} we have:
\beq\label{d1}
2\nabla^+(z)F^{\rm B}=\Phi (z).
\eeq
Equating coefficients in front of $z^{-k}+\bar z^{-k}$ for $k\geq 0$
in both sides,
we reproduce the result (\ref{Fvk}).

Now we are ready to pass to second order derivatives of $F^{\rm B}$ and
prove (\ref{h7b}). To this end, we should
find $\nabla^+ (z)\Phi (\zeta )=2\nabla^+ (z)\nabla^+ (\zeta )
F^{\rm B}$.
Here we will not discuss convergence of the
series $\nabla^+ (z)\Phi (\zeta )$ for $z\in {\sf B'}$, which is
the necessary assumption
for the harmonic continuation rule explained above.
To be sure that the class of domains having this property
is not empty, one may think of domains
and background charges that are close enough
to the uniformly charged disk,
in which case the proof of the convergence
is the matter of some routine estimates.
Applying Lemma \ref{lemma:lemma2} to 
$\Phi (\zeta )$ written as in (\ref{d3}), we get:
\beq\label{d5}
\nabla^+(z)\Phi (\zeta )=-(G_0^+ (z, \zeta ))^H,
\eeq
where $(...)^H$ means harmonic continuation 
with respect to the variable $z$.
The function $G_0^+ (z, \zeta )$ in the right-hand side 
is not harmonic in ${\sf D'}$ as written
because of the logarithmic singularities at $z =\zeta$
and $z =\bar \zeta$.
To find the harmonic continuation of this function,
we add to the right-hand side  
a function such that it is harmonic everywhere
in ${\sf D'}$ (including $\infty$) 
except at the points $\zeta$, $\bar \zeta$, 
where it has logarithmic
singularities $\log |\xi^{-1}-\zeta^{-1}|$
and $\log |\xi^{-1}-\bar \zeta^{-1}|$ (thus cancelling
the singularities of $G_0^+ (z, \zeta )$), and equal to zero on the
boundary. It is the function
$
G^+(\xi , \zeta )=G(\xi , \zeta )+G(\xi , \bar \zeta ).
$
Therefore, equation (\ref{d5}) can be written
as
\beq\label{sec2a}
G^+(z , \zeta )=G_0^+(z , \zeta )+2\nabla^+(z)\nabla^+(\zeta )F^{\rm B},
\eeq
or
\beq\label{sec2}
G^+(z , \zeta )=\log \Bigl |z^{-1}-\zeta^{-1}\Bigr |+
\log \Bigl |z^{-1}-\bar \zeta^{-1}\Bigr |+
\frac{1}{2} \Bigl (\nabla (z)+\nabla (\bar z)\Bigr )
\Bigl (\nabla (\zeta )+\nabla (\bar \zeta )\Bigr )F^{\rm B},
\eeq
which is (\ref{h7b}), and assertion $\mbox{ii})$ of Theorem 
\ref{theorem:F2a}
is proved. Note that equation (\ref{sec2a}) has the same form for any
function $\sigma (z)$.

\begin{figure}[t]
   \centering
        \includegraphics[angle=-00,scale=1.1]{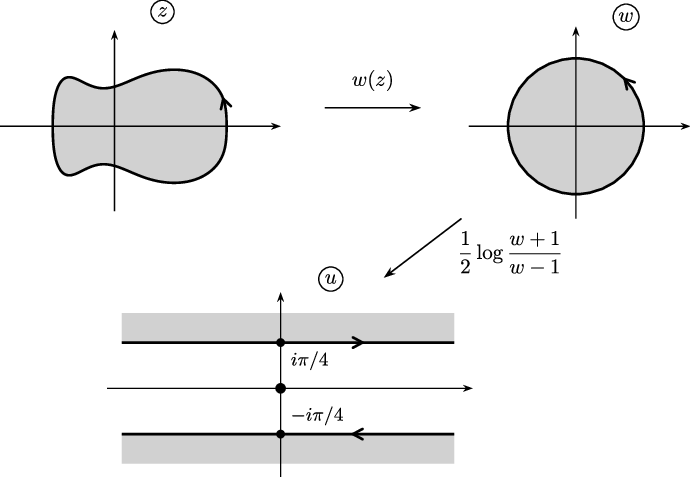}
        \caption{\it The conformal map implemented by the 
        function $u(z)$ represented as a composition of two. 
        The mappings are between the domains that are complimentary to 
        those shaded in gray.}
    \label{figure:u}
\end{figure}

It remains to prove assertion $\mbox{iii})$. To this end, we 
recall representation (\ref{Green4}) for 
the Green function $G^+(z, \zeta )$
Plugging it
into (\ref{sec2}) and separating holomorphic
parts in both variables, we get
$$
\log \frac{w(z)-w(\zeta )}{1-w(z)w(\zeta )} =
\log (z^{-1}-\zeta^{-1}) +\nabla (z)\nabla (\zeta )F^{\rm B},
$$
or
\beq\label{sec3}
\frac{w(z)-w(\zeta )}{1-w(z)w(\zeta )}=
(z^{-1}-\zeta^{-1})e^{\nabla (z)\nabla (\zeta )F^{\rm B}}.
\eeq
This is exactly the equation of the dispersionless large BKP
hierarchy for its $F$-function (\ref{L6a}),
so assertion $\mbox{iii})$ 
of Theorem \ref{theorem:F2a} is proved. 

\begin{remark}
Letting $\zeta \to \infty$,
we obtain an expression for the conformal mapping function:
\beq\label{w}
w(z)=z \, e^{-\nabla (z)\p_{t_0}F^{\rm B}}.
\eeq
Further, letting $z\to \infty$, we obtain the expression
$r=e^{\p_{t_0}^2F^{\rm B}}$ for the conformal radius.
\end{remark}

\begin{remark}
As is easy to see, the function $u(z)$ defined in (\ref{w2}) 
performs a conformal isomorphism between the 
exterior of the RS domain ${\sf D}$ and the infinite
strip $-i\pi/4 <{\rm Im}\, u \leq i\pi/4$ on the $u$-plane
(Fig. \ref{figure:u}).
\end{remark}

\subsection{$\mbox{RS}^-$ and KP}
\label{section:RS-}

Before passing to the small BKP case, 
we should outline an alternative approach to conformal mapping 
of RS domains based on the dispersionless KP hierarchy. It was
suggested in \cite{Z09}. 
Here, we present it in a more general setting, 
without assuming a uniform density of the background charge.

Consider a compact simply connected domain ${\sf B}$ in the
upper half-plane $\HH$ bounded by a non-self-intersecting
analytic curve $\gamma$ in $\HH$ with endpoints
$x_{-}$, $x_{+}$ on the real axis and
a segment of the real axis between them. This
segment will be called
the {\it base} of ${\sf B}$. Without loss of generality,
one can assume that $x_- < 0 < x_+$. 
In order to emphasize an analogy with slit domains manifested
in the common integrable structure of their conformal maps, 
such a domain was called {\it a fat slit} in \cite{Z09}. 
Denote ${\sf B'}=\HH \setminus {\sf B}$.

\begin{figure}[t]
   \centering
        \includegraphics[angle=-00,scale=1.0]{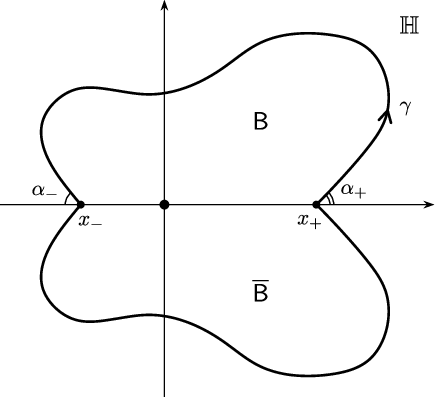}
        \caption{\it A fat slit ${\sf B}$
        in the upper half plane and the
        corresponding symmetric domain ${\sf D} = {\sf B} \cup
\bar {\sf B}$.}
    \label{figure:symdom}
\end{figure}

It is natural to treat fat slits as upper
halves of RS domains. Namely,
set ${\sf D} = {\sf B} \cup \bar {\sf B}$, where
$\bar {\sf B}$ is the domain in the lower half plane
which is obtained from ${\sf B}$ by complex conjugation
$z \to \bar z$ (Fig. \ref{figure:symdom}).
Any compact simply connected
RS domain
${\sf D}$ is a union of a fat slit and its complex conjugate.
However, compared to the RS domains 
discussed in the previous section, there is a significant difference:
the boundary of ${\sf D}$ is assumed to be analytic
everywhere {\it except the two points $x_-$, $x_+$ 
on the real axis} which are
allowed to be corner points.

\subsubsection{Electrostatic interpretation and reflection
principle}

As before, the RS domain ${\sf B} \cup \bar {\sf B}$
is filled with a background electric charge but
now its density in the upper half ${\sf B}$ is 
$-\sigma (z)<0$ while in the lower half it is $+\sigma (\bar z)>0$.
(it is assumed that the function $\sigma (z)$ 
such that $\sigma (\bar z)=-\sigma (z)$ is defined
in the whole plane, the charge density being
equal to $-\sigma$ inside ${\sf B}$, $+\sigma$ inside 
${\sf \bar B}$ and 0 everywhere else.) The total 
background charge is thus zero.
With a fixed function $\sigma$,
the 2D electrostatic potential 
\beq
\label{a21}
\Phi (z)=-\, \frac{2}{\pi}\int_{\sf B}
\log \left |
\frac{z-\zeta}{z-\bar \zeta}\right | \sigma (\zeta ) \, d^2 \zeta
\eeq
created by the 
domain is a functional of its shape.
Obviously, $\Phi (\bar z)=-\Phi (z)$ and $\Phi (x)=0$ for
$x\in \RR$.

\begin{figure}[t]
   \centering
        \includegraphics[angle=-00,scale=1.0]{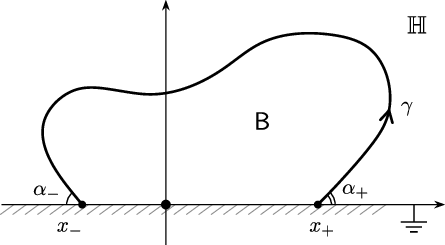}
        \caption{\it A fat slit ${\sf B}$
        in the presence of a grounded conductor  along the real axis.}
    \label{figure:symdomgraunded}
\end{figure}

\begin{remark}
An equivalent electrostatic interpretation is to consider a
charged domain ${\sf B} \subset \HH$ in the presence of a 
grounded conductor placed along the whole real axis
(Fig. \ref{figure:symdomgraunded}). Then, according
to the reflection principle,  
the opposite charge in the domain ${\sf \bar B}$ can be regarded as
a fictitious ``mirror'' charge.
This remark allows us to limit our consideration 
of the potential to the upper half-plane, which is what we will 
usually do below.
\end{remark}

In ${\sf B'}$, the potential (\ref{a21}) is a harmonic function of $z$.
Expanding it in a series as $z\to \infty$, we have:
\beq\label{a31}\Phi (z) =
i\sum_{k\geq 1}\frac{V_k}{k}(z^{-k} -\bar z^{-k}), 
\quad z\in \HH \setminus
{\sf B},
\eeq
where
\beq\label{a41}
V_k=\frac{2}{\pi}{\rm Im} 
\int_{\sf B} z^k \, \sigma (z) \, d^2 z , \quad  k\geq 1.
\eeq
In ${\sf B}$, the potential $\Phi (z)$ 
has both harmonic and non-harmonic parts.
The latter are due to the background charge.
We denote the non-harmonic part by $-U(z)$ and assume that
$U(0)=0$.
The function $U$ obeys the Poisson equation
$\p_z \p_{\bar z} U(z)=\sigma (z)$. This condition
defines it up to some harmonic terms. To fix them,
we impose the condition $\p_z U(z)=0$ for all $z=x\in \RR$.
For simplicity, we 
assume that $U$ is a polynomial of $z$ and $\bar z$.
It is easy to see that if
$$
\sigma (z)=\sum_{n,m\geq 1} mn T_{mn} z^{m-1}\bar z^{n-1}
$$ 
with some real $T_{mn}=T_{nm}$, then
\beq\label{U}
U(z)=2\! 
\sum_{m,n\geq 1} T_{mn}({\rm Im}\, z^m ) ({\rm Im}\, \bar z^n ).
\eeq
For example, if $\sigma (z)=1$ then $U(z)=-\frac{1}{2}(z-\bar z)^2$.

\begin{proposition}
For $z\in {\sf B}$ the function $\Phi (z)$ 
has the expansion
\beq\label{a61}
\Phi (z)= - U(z)-i
\sum_{k\geq 1}T_k (z^k -\bar z^{k}),
\eeq
where $U(z)$ is as in (\ref{U}),
\beq\label{Tk}
T_k = \frac{1}{\pi k}\, {\rm Re} \!
\int_{\gamma} \p_z U(z) z^{-k}dz, \qquad
k\geq 1,
\eeq
and $\gamma \subset \p {\sf B}$ is the {\it non-closed} contour
consisting of the part of the boundary that lies in $\HH$.
The moments $T_k$ have an equivalent integral representation 
of the form
\beq\label{Tka}
T_k=\frac{2}{\pi k}\, {\rm Im}\int_{{\sf B}_R\setminus {\sf B}}
\! z^{-k}\sigma (z) \, d^2 z +C_k,
\eeq
where ${\sf B}_R\subset \HH$ is a half-disk of large 
enough radius $R$ such that ${\sf B}\subset {\sf B}_R$ and 
$C_k$ are constants that do not depend on the shape of ${\sf B}$.
\end{proposition}

\noindent
{\it Proof.} 
The proof uses the Green formula (\ref{Greenformula}) 
applied to the domains ${\sf B}$ and ${\sf B}_R \setminus {\sf B}$
and is
completely similar to the proofs of Proposition 
\ref{proposition:tk1} and Corollary \ref{corollary:tk1}.

\square

\begin{example}
Set $\sigma (z)=1$  and
let ${\sf B}$ be the half-disk of radius $R$:
$|z|\leq R$, ${\rm Im} \, z \geq 0$. Then an easy
calculation gives
$$
T_k = \frac{4 R^{2-k}}{\pi k^2 (2\! -\! k)} \quad
\mbox{for odd $k$}\,, \quad
\mbox{$T_k =0\; $ for even $k$}.
$$
\end{example}

\begin{remark}\label{remark:moments2}
The sets of real quantities $\{V_k\}$ and $\{T_k\}$ 
are a kind of two complimentary sets of harmonic
moments of ${\sf B}$ and ${\sf B'}$, similarly
to what is claimed in Remark \ref{remark:moments1} for the
moments $\{v_k\}$ and $\{t_k\}$. However, in the present case
there are no moments like $V_0$ and $T_0$. 
The representation (\ref{Tka}) for the moments $T_k$ is convenient
for finding their variations: the constants $C_k$ are irrelevant 
because only increments of moments caused by changing the shape of
${\sf B}$ are essential.
\end{remark}

\begin{remark}
As is easily deduced 
from the Green theorem,
the moments $V_k$ have a contour integral representation
similar to (\ref{Tk}):
\beq\label{a81}
V_k =-\frac{1}{\pi}\, {\rm Re} \!
\int_{\gamma} \p_z U(z) z^{k}dz, \qquad
k\geq 1.
\eeq
\end{remark}

In fact the set of moments $T_1, T_2, \ldots$ provides an
alternative set of local coordinates in the space of compact 
RS domains. Namely, the following analogue of Proposition 
\ref{proposition:coordinates2} holds true:

\begin{proposition}\label{proposition:coordinates2}
Let ${\sf B}(t)$ be a one-parametric deformation of a given 
simply connected 
compact domain ${\sf B}$ (regarded as the upper half of an RS domain
${\sf D}\ni 0$)
such that
${\sf B}(0)={\sf B}$. If $\p_t T_k=0$ in some
interval $t\in (-\epsilon , \epsilon )$ for all $k\geq 1$, then 
the deformation is trivial, i.e.,
${\sf B}(t)={\sf B}$ for all $t$ in this interval.
Moreover, for any small enough $\epsilon_n \in \RR$ there
is a deformation of ${\sf B}$ such that all moments $T_k$ with
$k\neq n$ are fixed while the $n$-th moment is $T_n +\epsilon_n$.
\end{proposition}

\noindent
Under certain conditions imposed on the function $\sigma (z)$, 
which we do not discuss here, this statement can be 
proven using reasoning similar to that presented 
in \cite{Z09}, where a detailed proof is 
given for the case $\sigma (z)=1$.

Now we are ready to formulate the main theorem of this section.

\begin{theorem}\label{theorem:F3a}
Let ${\sf D}={\sf B}\cup {\sf \bar B}$ be a compact simply-connected 
domain, with ${\sf B}$ and ${\sf \bar B}$ being its two conjugated 
upper and lower halves.
Let ${\sf B}$ (respectively, ${\sf \bar B}$) 
be filled with the background charge with
density $-\sigma (z)$ (respectively, $+\sigma (\bar z)$).
Introduce the functional
\beq\label{Fb1}
F^{\rm KP}\, =   \frac{1}{\pi^2}
\int_{\sf B} \!\int_{\sf B} \!
\log \left |
\frac{z\! -\! \zeta }{z\! -\! \bar \zeta} \right |\, 
\sigma (z)\sigma (\zeta )\, d^2 z  d^2 \zeta 
\eeq
regarded as a function of the harmonic moments $T_k$ (\ref{Tk}).
Then:
\begin{itemize}
\item[i)]
The first partial derivatives 
of $F^{\rm KP}$ with respect to the $T_k$'s 
yield the complimentary moments $V_k$ (see (\ref{a41}) or (\ref{a81})):
\beq\label{h6b1}
V_k=-\, \frac{\p F^{\rm KP}}{\p T_k}, \qquad k\geq 1;
\eeq
\item[ii)]
The antisymmetric Green function $G^-(z, \zeta )=G(z, \zeta )-
G(z, \bar \zeta )$ of the Dirichlet boundary
problem in $\CC \setminus {\sf D}$ 
is given by
\beq\label{h7b1}
\begin{array}{l}
G^-(z, \zeta )= G_0^-(z, \zeta )-
2\nabla^-(z)\nabla^-(\zeta )F^{\rm KP},
\end{array}
\eeq
where 
$\displaystyle{
G_0^-(z, \zeta )=\left |\frac{z-\zeta}{z-\bar \zeta}\right |}
$
and
\beq\label{nabla-}
\nabla^-(z)=\frac{1}{2i}\Bigl (D(z)-D(\bar z)\Bigr )=
\sum_{k\geq 1}\frac{1}{2ik}\Bigl (z^{-k}-\bar z^{-k}\Bigr )
\p_{T_k};
\eeq
\item[iii)]
The function $F^{\rm KP}({\bf t})$ is the $F$-function
of the dispersionless KP hierarchy.
\end{itemize}
\end{theorem}

\noindent
This theorem is proven below using the same method as for the
large BKP.
Basically, the proof is similar to that of Theorem 
\ref{theorem:F2a}, so we will omit some details.

\subsubsection{The variational principle}

Consider a charge with a density $\rho (z)$ distributed over 
the entire upper half-plane $\HH$, together with the ``mirror-symmetric''
charge in the lower half-plane with the opposite density $-\rho(\bar z)$.
This charge is in the field created by the background charge
in ${\sf B}\cup {\sf \bar B}$, i.e.,
in the potential $\Phi$ (\ref{a21}).
The electrostatic energy functional ${\cal E}^-$ of 
the antisymmetric $\rho$-charge is
\beq\label{var1a}
\begin{array}{lll}
{\cal E}^-[\rho ]&= &\displaystyle{-\frac{2}{\pi^2}
\int_{\HHH}\! \int_{\HHH}  \log|z\! - \! \zeta |\, \rho(z)
\rho(\zeta ) \, d^2 z \,d^2 \zeta  \,+\, 
\frac{2}{\pi^2}
\int_{\HHH}\! \int_{\HHH}  \log|z\! - \! \bar \zeta |\, \rho(z)
\rho(\zeta ) \, d^2 z \,d^2 \zeta }
\\ && \\
&& \phantom{aaaaaaa}\displaystyle{
- \, \frac{2}{\pi}\int_{\HHH} \Phi (z) \rho (z)\, d^2 z}.
\end{array}
\eeq

Clearly, the distribution of the
$\rho$-charge completely 
neutralizing the background char\-ge at any point
of the plane gives minimum to the energy functional.
Denote the density of this distribution by $\rho_0$:
$$
\rho_0(z)=\left \{
\begin{array}{l}
\phantom{-} \sigma (z), \;\; z\in {\sf B},
\\
-\sigma (\bar z), \;\; z\in {\sf \bar B},
\\
\phantom{--} 0, \;\, \; \;\; z\in \CC \setminus {\sf D}. 
\end{array}\right.
$$
At the minimum, the functional ${\cal E}^-$
is equal to the electrostatic energy $E^-_0$ of the background charge
(with the sign ``minus''): ${\cal E}^-[\rho_0]=E^-_0$. 
Set
\beq\label{Fa1}
F^{\rm KP}\, = \frac{1}{2}\, {\cal E}^-[\rho_0]\, = \frac{1}{\pi^2}
\int_{\rm B} \!\!\int_{\sf B} \!
\log \left 
|\frac{z\! -\! \zeta}{z\! -\! \bar \zeta}\right |\, 
\sigma (z)\sigma (\zeta )
d^2 z  d^2 \zeta .
\eeq
Plugging $\Phi (z)$ in the form (\ref{a61}) 
into (\ref{var1a}) and proceeding in the same way as
in Section \ref{subsection:var1}, we obtain:
\beq\label{Fvk1}
\frac{\p F^{\rm KP}}{\p T_k}=-V_k, \quad k\geq 1.
\eeq

%%%%%%%%%%%%%%%%%%%%%%%%%%%%%%

\subsubsection{Laplacian deformations of fat slits}

As before, we will describe small deformations of 
fat slits ${\sf B}$ 
by infinitesimal normal displacements $\delta n(\xi )$ 
at any point $\xi \in \gamma$. To avoid any problems at the
points $x_{\pm}$, we assume that $\delta n(x_{\pm} )=0$.
This means that we will 
consider only those deformations that leave the base 
$[x_- , x_+]$
fixed.
In particular, consider the class of deformations $\delta_a^-$
(with $a\in {\sf B'}$) defined using the antisymmetric
Green function (\ref{Green5}) as follows:
\beq\label{def1a}
\delta_a^-n (\xi )=-\, \frac{\epsilon}{2\sigma (\xi )}
\, \p_{n_{\xi}}G^-(a, \xi ), \quad \epsilon \to 0, \; \xi \in \gamma .
\eeq
For these deformations to be well defined near the points
$x_{-}$, $x_{+}$, we assume that the angles $\alpha_{\pm}$
between the curve $\gamma$ and the real axis are strictly acute:
$0<\alpha_{\pm}<\pi /2$ (see Fig. \ref{figure:symdom}).
Since $p'(\xi ) 
\sim (\xi -x_{\pm})^{\frac{\pi}{\alpha_{\pm}}-1}$
around the corner points, it is seen from (\ref{G43}) that
the normal velocity of the
boundary near the corner points tends to zero
as $\xi \to x_{\pm}$ and, moreover, so does the angular velocity
of the parts of the boundary near the corners (which is of order
$|p''(z)|$).
This means that the points $x_{\pm}$ and the angles
$\alpha_{\pm}$ remain fixed.
For not strictly acute angles $\alpha_+$, $\alpha_-$
the situation is much
more complicated. For example,
the angles can immediately
jump to other values and the deformations are not always
well defined (see \cite{KLV}). This case needs further
investigation.

\begin{remark}
To avoid a misunderstanding, it is necessary to note that unlike
the function $G^+(a, \xi )$ which is strictly negative for all
$a \in {\sf D'}$, $\xi \in \Gamma$, the function 
$G^-(a, \xi )$ is still negative for $\xi \in \gamma$ but positive
for $\xi \in \bar \gamma$. Therefore, 
in order for the RS domain to remain symmetric 
as a result of the deformation, equation (\ref{def1a})
has to be extended into the lower half-plane as 
\beq\label{def1b}
\delta_a^-n (\xi )= \frac{\epsilon}{2\sigma (\xi )}
\, |\p_{n_{\xi}}G^-(a, \xi )|, \quad \epsilon \to 0, \; \xi \in \Gamma .
\eeq
\end{remark}

\begin{lemma}\label{lemma:lemma1a}
Let ${\cal A}$ be a functional in the space of fat slits
regarded as a function of the moments $T_k$, then for any
$z\in {\sf B'}$ it holds:
\beq\label{def2a}
\delta_z^-{\cal A}=-2\epsilon \nabla^- (z){\cal A},
\eeq
where the operator $\nabla^-(z)={\rm Im}\, D(z)$ 
is given by (\ref{nabla-}).
\end{lemma}

\noindent
{\it Proof.} The proof is similar to that of Lemma \ref{lemma:lemma1}.
Variations of the moments are
\beq\label{def3c}
\begin{array}{c}
\displaystyle{
\delta_{z}^{-}T_k = -\, \frac{2}{\pi k}\int_{\gamma}
{\rm Im} (\xi^{-k})\delta_{z}^{-}n(z)\sigma (\xi )|d\xi |}
\\ \\
\displaystyle{ =\, 
\frac{\epsilon}{\pi k}\int_{\gamma}
{\rm Im} (\xi^{-k})\p_{n_{\xi}} G^- (z,\xi )|d\xi |
\, = \,
-\, \frac{2\epsilon}{k}\, {\rm Im} (z^{-k}),}
\end{array}
\eeq
where the last equality
follows from the Poisson formula (\ref{Green3}) for antisymmetric
functions. Now, given a functional
${\cal A}$ on the space of fat slits, and assuming that
it is a function of the moments $T_k$ only, we have:
$$
\delta_{z}^{-}{\cal A} =\sum_{k\geq 1}
\frac{\p {\cal A}}{\p T_k}\, \delta_{z}^{-} T_k =
-2\epsilon \sum_{k\geq 1}\frac{1}{k}\,
{\rm Im } (z^{-k})\frac{\p {\cal A}}{\p T_k}
= -2\epsilon \nabla^- (z){\cal A} \, .
$$
\square

\begin{lemma}\label{lemma:lemma2a}
Let $X(z)$ be an antisymmetric function, i.e., $X(\bar z)=-X(z)$,
and, in particular,
$X(x)=0$ for $x\in \RR$.
Let ${\cal X}$ be a functional of the form
$\displaystyle{
{\cal X}=\int_{\sf B}X(\zeta )\sigma (\zeta )d^2\zeta}$,
then 
\beq\label{X1a}
\nabla^-(z) {\cal X}=-\frac{\pi}{2} X^H(z),
\eeq
where $X^H$ is the harmonic continuation of 
$X$ from the boundary of ${\sf D}$ to $\CC\setminus {\sf D}$. 
\end{lemma}

\noindent
{\it Proof.}
We have, using the Poisson formula:
$$
\delta_z^- {\cal X}=\int_{\gamma}X(\zeta )\sigma (\zeta )
\delta_z^-n(\zeta )|d\zeta |=-\frac{\epsilon}{2}
\int_{\gamma}X(\zeta )\p_{n_{\zeta}}G^-(z, \zeta )|d\zeta |
=\epsilon \pi X^H(z).
$$
The relation (\ref{X1a}) then follows from Lemma \ref{lemma:lemma1a}.
\square

In complete analogy to how it was done for $F^{\rm B}$, 
one can show, using the two lemmas above, that
$
\nabla^-(z)F^{KP} =-\epsilon \Phi (z)
$ 
and 
\beq\label{Fvk2}
2\nabla^-(z)F^{\rm KP}=\Phi (z),
\eeq
which is equivalent to (\ref{Fvk1}).
Moreover, we have:
$$
2\nabla^-(z)\nabla^-(\zeta )F^{\rm KP}=\nabla^-(z)\Phi (\zeta )
=G_0^-(z, \zeta )-G^-(z, \zeta ),
$$
hence
\beq\label{sec3a}
G^-(z, \zeta )=G_0^-(z, \zeta )-
2\nabla^-(z)\nabla^-(\zeta )F^{\rm KP}.
\eeq
This relation is the ``antisymmetric'' counterpart of
(\ref{sec2a}). Writing it as
$$
\log \left |\frac{p(z)-p(\zeta )}{p(z)-
p(\vphantom{\displaystyle{\frac{a}{a}}}\bar \zeta )}\right |^2
=\log \left |\frac{z-\zeta}{\vphantom{\displaystyle{\frac{a}{a}}}
z-\bar \zeta}\right |^2
+\Bigl (D(z)-D(\bar z)\Bigr )\Bigl (D(\zeta )-D(\bar \zeta )\Bigr )
F^{\rm KP}
$$
and separating the holomorphic part in both variables, 
we obtain:
$$
\log \Bigl (p(z)-p(\zeta )\Bigr )=\log (z-\zeta )+
D(z)D(\zeta )F^{\rm KP},
$$
or
\beq\label{KP11}
e^{D(z)D(\zeta )F^{\rm KP}}=\frac{p(z)-p(\zeta )}{z-\zeta}.
\eeq
This is the dKP equation (\ref{kp12}). The confomal mapping function
$p(z)$ is obtained from it in the limit $\zeta \to \infty$:
\beq\label{p(z)1}
p(z)=z-D(z)\p_{T_1}F^{\rm KP}.
\eeq
So, all assertions of Theorem \ref{theorem:F3a} are proved.

\section{DRS domains}

\begin{figure}[t]
   \centering
        \includegraphics[angle=-00,scale=1.1]{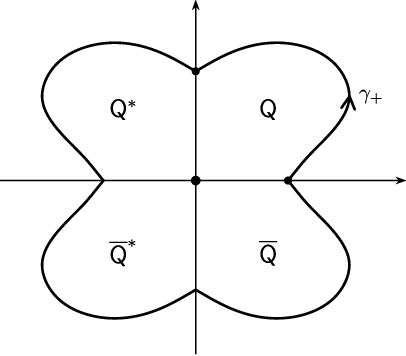}
        \caption{\it A doubly reflection-symmetric (DRS) domain.}
    \label{figure:DRSdomain}
\end{figure}

In this section we show how
the small BKP hierarchy with zero dispersion is realized by
conformal maps of simply connected
{\it doubly reflection-symmetric domains} (DRS domains).
A DRS domain ${\sf D}$ is a compact domain that is 
symmetric with respect to both the real and imaginary axes,
i.e., with respect to the transformations $z\mapsto \bar z$ and
$z\mapsto z^* =-\bar z$ (Fig. \ref{figure:DRSdomain}).
In other words, the upper half ${\sf B}$ of an RS domain ${\sf D}$
should be, in addition, symmetric with respect to the imaginary
axis: ${\sf B}={\sf Q}\cup {\sf   Q^*}$, or
${\sf D}={\sf B}\cup  {\sf  \bar B}=
{\sf Q}\cup {\sf Q^*}\cup {\sf \bar Q}\cup {\sf \bar Q^*}$.
Here ${\sf Q}$ is the part of ${\sf D}$ 
located in the upper right quadrant of the plane.

\subsection{$\mbox{DRS}^{\pm \pm}$ and small BKP}

Accordingly, the density of background charge should be doubly
(anti)symmetric. One of possible
choices of the function $\sigma$ (which is the density with
opposite sign) is
\beq\label{sigmaDRS}
\begin{array}{cclccl}
\phantom{-}\sigma (-\bar z) &\mbox{for}& z\in {\sf Q^*}, &\;\;
\phantom{-}\sigma (z) &\mbox{for}& z\in {\sf Q},
\\ &&&&& \\
-\sigma (-z) &\mbox{for} &  z\in {\sf \bar Q^*}, & \;\;
-\sigma (\bar z) & \mbox{for} &  z\in {\sf \bar Q}.
\end{array}
\eeq
This can be depicted schematically as follows:
\beq\label{DRS1}
\begin{array}{c}
\mbox{
\begin{tabular}{c|c}
$\begin{array}{l}
\phantom{\sigma } \\
\phantom{-}\sigma (-\bar z)\\ 
\phantom{\sigma }
\end{array}$ 
$\phantom{}$ & 
$\phantom{i}$ $\begin{array}{l}\phantom{\sigma }\\
\phantom{-}\sigma (z)\\ 
\phantom{\sigma }
\end{array}$ $\phantom{}$ \\
\hline
$\begin{array}{l}
\phantom{\sigma } \\
-\sigma (-z)\\ 
\phantom{\sigma }
\end{array}$ 
$\phantom{}$ & 
$\phantom{a}$ $\begin{array}{l}\phantom{\sigma }\\
-\sigma (\bar z)\\ 
\phantom{\sigma (z)}
\end{array}$ $\phantom{}$ 
\end{tabular}
}
\\ \\
\mbox{\; DRS}^{\pm \pm}
\end{array}
\eeq
Three other possible choices will be discussed later.

The electrostatic potential created by the background charge
is, therefore,
\beq\label{bkp1}
\Phi (z)=-\frac{2}{\pi}\int_{\sf Q} g_0(z, \zeta )\sigma (\zeta )
d^2 \zeta ,
\eeq
where
\beq\label{g0}
g_0(z, \zeta )=
\log \left |\frac{z-\zeta}{z+\zeta}\right |-
\log \left |\frac{z-\bar \zeta}{z+\bar \zeta}\right |.
\eeq
Note that $\Phi (z)=\Phi (-\bar z )=-\Phi (\bar z)$.
The function $U(z)$ (\ref{U}) in this case, in
addition to the property $\p_zU(z)=0$ for all $z=x\in \RR$, 
satisfies the
property
\beq\label{U1}
\p_{\zeta}U(\zeta )\Bigr |_{\zeta =z} =-
\p_{\bar \zeta}U(\zeta )\Bigr |_{\zeta =-\bar z}.
\eeq
In particular, $\p_z U(z)$ on the imaginary axis is
purely imaginary.

Similarly to (\ref{a31}), we have:
\beq\label{bkp3}
\Phi (z)=i\sum_{k\geq 1}\frac{1}{k}(z^{-k}-\bar z^{-k}) V_k,
\quad z\in \HH \setminus {\sf B},
\eeq
where
\beq\label{bkp4}
V_k =\left \{
\begin{array}{ll}
\displaystyle{
\frac{4}{\pi}\, {\rm Im} \int_{\sf Q}z^k \sigma (z) \, d^2 z,}
& k=2\ZZ_+ +1,
\\ & \\
\, \,\, 0, & k\in 2\ZZ_+ .
\end{array} \right.
\eeq
Inside ${\sf B}$ we have
\beq\label{bkp5}
\Phi (z)=-U(z)-i\sum_{k\geq 1}T_k (z^{k}-\bar z^{k}),
\quad z\in {\sf B},
\eeq
where
\beq\label{bkp6}
T_k =\left \{
\begin{array}{ll}
\displaystyle{
\frac{2}{\pi k}\, {\rm Re} \int_{\gamma_+}\p_z U(z)
z^{-k} dz,}
& k=2\ZZ_+ +1,
\\ & \\
\, \,\, 0, & k\in 2\ZZ_+ .
\end{array} \right.
\eeq
Here and below $\gamma_+$ is the part of the curve $\gamma$ 
located in the right upper quadrant. We see that
the sums in (\ref{bkp3}) and (\ref{bkp5}) 
can be restricted to odd $k$. The expression (\ref{Tka}) for
$T_k$ with odd $k$ also holds. For the variation, we have:
\beq\label{bkp7}
\delta T_k =-\frac{4}{\pi k} \, {\rm Im}\int_{\gamma_+}\!
z^{-k} \delta n (z) \sigma (z)\, |dz|, \quad k\in 2\ZZ_+ +1.
\eeq
To preserve the symmetry of the domain,
the deformation 
$\delta n$ should be such that $\delta n(z)=\delta n(\bar z)=
\delta n(-\bar z)=\delta n (-z)$.

The energy functional (\ref{var1a}) and subsequent 
consideration can be easily specified
to the DRS case. Omitting the details, we just point out that
the functional $F^{\rm KP}$ (\ref{Fa1}) for DRS-domains 
can be written as
\beq\label{bkp8}
F^{\rm KP}=\frac{2}{\pi^2}\int_{\sf Q}\! \int_{\sf Q}
g_0(z, \zeta )\, d^2 z d^2 \zeta ,
\eeq
where $g_0(z, \zeta )$ is the bare doubly
(anti)symmetric Green function (\ref{g0}). It is a function
of the moments $T_1, T_3, T_5, \ldots $ with odd indices.

Note that the Green function for DRS domains has the symmetry
$$
G(z, \zeta )=G(\bar z, \bar \zeta )=G(-\bar z, -\bar \zeta )=
G(-z, -\zeta ).
$$
To proceed, it is convenient to introduce the doubly (anti)symmetric
Green function
\beq\label{g}
g(z, \zeta )=G^-(z, \zeta )-G^-(z, -\zeta )=
G^-(z, \zeta )+G^-(-\bar z, \zeta )
\eeq
and define the analogues of Laplacian deformations (\ref{def1a}) as
\beq\label{bkp10}
\delta_a^{o} n(\xi )=-\, \frac{\epsilon}{2\sigma (\xi )}\,
\p_{n_{\xi}} g(a, \xi ).
\eeq
By virtue of (\ref{g}) we have $\delta_{z}^{o}=\delta_{z}^{-}+
\delta_{-\bar z}^{-}$, and so we can apply the results of 
the previous section. We thus get:
\beq\label{bkp11}
\delta_{z}^{o}\, T_k =-\frac{4\epsilon}{k}\, {\rm Im} (z^{-k}), \quad
k\in 2\ZZ_++1,
\eeq
and
\beq\label{bkp12}
\delta_{z}^{o}{\cal A}=2i \epsilon \Bigl (D^{o}(z)-D^{o}(\bar z)\Bigr )
{\cal A},
\eeq
which is the DRS analogue of (\ref{def2a}). 
Here
$\displaystyle{
D^{o}(z)=\sum_{k\geq 1, \, {\rm odd}}\frac{z^{-k}}{k}\, \p_{T_k},}
$
as in (\ref{db1}). The DRS analogue of Lemma \ref{lemma:lemma2a}
is as follows.

\begin{lemma}\label{lemma:lemma2b}
Let $X(z)$ be a function such that $X(z)=X(-\bar z)=-X(\bar z)=-X(-z)$.
Let ${\cal X}$ be a functional of the form
$\displaystyle{
{\cal X}=\int_{\sf Q}X(\zeta )\sigma (\zeta )d^2\zeta}$,
then 
\beq\label{X1b}
i\Bigl (D^{o}(z)-D^{o}(\bar z)\Bigr ) {\cal X}=\frac{\pi}{2} X^H(z),
\eeq
where $X^H$ is the harmonic continuation of 
$X$ from the boundary of ${\sf D}$ to $\CC \setminus {\sf D}$. 
\end{lemma}

\noindent
Using this lemma, we obtain:
\beq\label{bkp13}
i\Bigl (D^{o}(z)-D^{o}(\bar z)\Bigr ) F^{\rm KP}=-\Phi (z),
\eeq
hence
$\p F^{\rm KP}/\p T_k=-V_k$
for odd $k\geq 1$.

Finally, in the same way as before, i.e., acting by
the operator $D^{o}(z)-D^{o}(\bar z)$ to
$\Phi (\zeta )$ and using Lemma \ref{lemma:lemma2b},
we obtain the DRS analogue of equation (\ref{sec3a}):
\beq\label{bkp15}
g(z, \zeta )=g_0(z, \zeta )+
\Bigl (D^{o}(z)-D^{o}(\bar z)\Bigr ) 
\Bigl (D^{o}(\zeta )-D^{o}(\bar \zeta )\Bigr )F^{\rm KP}.
\eeq
Now, using the fact that for DRS domains $p(z)$ is an odd 
function, we can express $g(z, \zeta )$ through it as follows:
\beq\label{bkp16}
g(z, \zeta )=\log \left | \frac{p(z)-
\vphantom{\displaystyle{\int}}p(\zeta )}{p(z)+p(\zeta )}
\right |-
\log \left |\frac{p(z)-
\vphantom{\displaystyle{\int}}p(\bar \zeta )}{p(z)+
p(\bar \zeta )} \right |.
\eeq
Plugging this into (\ref{bkp15}) and extracting the holomorphic
part in both variables, we get:
\beq\label{bkp17}
\log \frac{p(z)-p(\zeta )}{p(z)+p(\zeta )}=
\log \frac{z-\zeta}{z+\zeta} +2D^o (z)D^0(\zeta )F^{\rm KP},
\eeq
or
\beq\label{bkp18}
\frac{z-\zeta}{z+\zeta}\, e^{2D^o (z)D^0(\zeta )F^{\rm KP}}=
\frac{p(z)-p(\zeta )}{p(z)+p(\zeta )}.
\eeq
We see that being rewritten for the function 
$F^{\rm b}=\frac{1}{2}F^{\rm KP}$,
this equation coincides with the dispersionless Hirota-Miwa
eqution (\ref{db4}) for the small BKP hierarchy.

To conclude, we have proved the following theorem.

\begin{theorem}\label{theorem:F3b}
Let 
${\sf D}={\sf Q}\cup {\sf Q^*}\cup {\sf \bar Q}\cup {\sf \bar Q^*}$
be a compact simply-connected DRS
domain, with ${\sf Q}$ being its part located in the right upper
quadrant of the plane.
Let ${\sf Q}$ 
be filled with the background charge with density $-\sigma (z)$
(anti)symmetrically extended to ${\sf Q^*}$, ${\sf \bar Q}$,
and ${\sf \bar Q^*}$
as in (\ref{sigmaDRS}).
Introduce the functional
\beq\label{Fb1b}
F^{\rm b}\, =   \frac{1}{\pi^2}
\int_{\sf Q} \!\int_{\sf Q} \!
\log \left |
\frac{(z\! -\! \zeta ) (z\! +
\! \bar \zeta )}{(z\! -\! \bar \zeta )(z\! +\! \zeta )} \right |\, 
\sigma (z)\sigma (\zeta )\, d^2 z  d^2 \zeta 
\eeq
regarded as a function of the harmonic moments $T_k$ (\ref{bkp6})
with odd $k$.
Then:
\begin{itemize}
\item[i)]
The first partial derivatives 
of $F^{\rm b}$ with respect to the $T_k$'s 
yield the complimentary moments 
\beq\label{vbk}
V^{\rm b}_k=\frac{2}{\pi}\, {\rm Im}\int_{\sf Q}z^k \sigma (z)\,
d^2 z, \quad k\in 2\ZZ_++1,
\eeq
namely,
\beq\label{h6b1b}
V^{\rm b}_k=-\, \frac{\p F^{\rm b}}{\p T_k}, 
\quad k\in 2\ZZ_++1;
\eeq
\item[ii)]
The doubly (anti)symmetric Green function 
$g^-(z, \zeta )=G^-(z, \zeta )-
G^-(z, \bar \zeta )$ of the Dirichlet boundary
problem in $\CC \setminus {\sf D}$ 
is given by
\beq\label{h7b1b}
\begin{array}{l}
g(z, \zeta )= g_0^-(z, \zeta )+
\Bigl (D^{o}(z)-D^{o}(\bar z)\Bigr ) 
\Bigl (D^{o}(\zeta )-D^{o}(\bar \zeta )\Bigr )F^{\rm KP},
\end{array}
\eeq
where 
$\displaystyle{
g_0(z, \zeta )=\left |\frac{z-\zeta}{z+\zeta}\right |-
\left |\frac{z-\bar \zeta}{z+\bar \zeta}\right |
}$;
\item[iii)]
The functional $F^{\rm b}$ regarded 
as a function of the harmonic moments $T_1, T_3, T_5, \ldots$,
is the $F$-function
of the dispersionless small BKP hierarchy.
\end{itemize}
\end{theorem}

\subsection{Other cases: $\mbox{DRS}^{++}$, 
$\mbox{DRS}^{\mp \pm}$ and $\mbox{DRS}^{-+}$}

It remains to see what happens in the three other possible cases
of the charge distridution. They are, in addition to (\ref{DRS1}):

\beq\label{othercases}
\begin{array}{c}
\mbox{
\begin{tabular}{c|c}
$\begin{array}{l}
\phantom{\sigma } \\
\sigma (-\bar z)\\ 
\phantom{\sigma }
\end{array}$ 
$\phantom{}$ & 
$\phantom{i}$ $\begin{array}{l}\phantom{\sigma }\\
\sigma (z)\\ 
\phantom{\sigma }
\end{array}$ $\phantom{}$ \\
\hline
$\begin{array}{l}
\phantom{\sigma } \\
\sigma (-z)\\ 
\phantom{\sigma }
\end{array}$ 
$\phantom{}$ & 
$\phantom{a}$ $\begin{array}{l}\phantom{\sigma }\\
\sigma (\bar z)\\ 
\phantom{\sigma (z)}
\end{array}$ $\phantom{}$ 
\end{tabular}
}
\\ \\
\mbox{\; DRS}^{++}
\end{array}
\;
\begin{array}{c}
\mbox{
\begin{tabular}{c|c}
$\begin{array}{l}
\phantom{\sigma } \\
-\sigma (-\bar z)\\ 
\phantom{\sigma }
\end{array}$ 
$\phantom{}$ & 
$\phantom{a}$ $\begin{array}{l}\phantom{\sigma}\\
\phantom{-}\sigma (z)\\ 
\phantom{\sigma }
\end{array}$ $\phantom{}$ \\
\hline
$\begin{array}{l}
\phantom{\sigma } \\
\phantom{-}\sigma (-z)\\ 
\phantom{\sigma }
\end{array}$ 
$\phantom{}$ & 
$\phantom{a}$ $\begin{array}{l}\phantom{\sigma}\\
-\sigma (\bar z)\\ 
\phantom{\sigma }
\end{array}$ $\phantom{}$ 
\end{tabular}
}\\ \\
\mbox{\; DRS}^{\mp \pm}
\end{array}
\;
\begin{array}{c}
\mbox{
\begin{tabular}{c|c}
$\begin{array}{l}
\phantom{\sigma } \\
-\sigma (-\bar z)\\ 
\phantom{\sigma }
\end{array}$ 
$\phantom{}$ & 
$\phantom{a}$ $\begin{array}{l}\phantom{\sigma }\\
\sigma (z)\\ 
\phantom{\sigma (z)}
\end{array}$ $\phantom{}$ \\
\hline
$\begin{array}{l}
\phantom{\sigma } \\
-\sigma (-z)\\ 
\phantom{\sigma }
\end{array}$ 
$\phantom{}$ & 
$\phantom{a}$ $\begin{array}{l}\phantom{\sigma}\\
\sigma (\bar z)\\ 
\phantom{\sigma }
\end{array}$ $\phantom{}$ 
\end{tabular}
}
\\ \\
\mbox{\; DRS}^{-+}
\end{array}
\eeq

\noindent
It is easy to see that they are reduced to the already considered
cases. Indeed, for $\mbox{DRS}^{++}$ and $\mbox{DRS}^{\mp \pm}$
the potential can be written as
\beq\label{other1}
\Phi (z)=-\frac{2}{\pi}\int_{\sf Q}G_0^{\pm} (z^2, \zeta^2)
\sigma (\zeta )\, d^2\zeta
\eeq
(the $\pm$ sign corresponds to the first and the second cases
respectively). Passing to the new variable $Z=z^2$, we write
it in the form
\beq\label{other2}
\tilde \Phi (Z)=\Phi (\sqrt{Z})=-\frac{2}{\pi}
\int_{\tilde {\sf B}}G_0^{\pm}(Z, Z') \tilde \sigma (Z')\,
d^2 Z',
\eeq
where $\tilde {\sf B}$ is the image of ${\sf Q}$ under the map
$z\mapsto z^2 =Z$ and
$\displaystyle{
\tilde \sigma (Z)=\frac{\sigma (\sqrt{Z})}{4|Z|}.}
$
Note that the moments with odd indices are zero in the both cases,
and local coordinates in the space of DRS domains are moments
$t_{2k}$ with even indices.
Changing $t_{2k}\to t_k$, we reduce these cases to the 
$\mbox{DRS}^+$ and $\mbox{DRS}^-$ ones, respectively, i.e., to the
large BKP and KP hierarchies.

The remaining case $\mbox{DRS}^{-+}$ is even simpler: it is
reduced to
$\mbox{DRS}^{\pm \pm}$ by the transformation $z\mapsto iz$.

\section{Conclusion}

The main result of the present work is the extension 
of the methods and results of the works 
\cite{MWWZ00,WZ00,Ztmf} and \cite{Z09},
which revealed a deep connection between 
integrable hierarchies of type A (Toda, KP) 
in the dispersionless limit and classical problems 
of complex analysis (such as conformal mappings, 
boundary value problems, and the inverse problem 
of potential theory) to hierarchies of type B (large and small BKP).

In a nutshell, the main new message is the following.
If the 2D Toda hierarchy (with zero dispersion)
governs conformal mappings of 
simply connected domains of arbitrary shape 
in the complex plane (whose boundary is a Jordan curve) 
onto the unit disk, then the BKP-type hierarchies are similarly related to mappings of domains that possess a certain symmetry with respect to reflections. Specifically, large BKP hierarchy governs mappings of domains symmetric with respect to the real axis, and small BKP governs mappings of domains that are symmetric not only with respect to the real axis but also with respect to the imaginary axis.

To establish the connection with a particular hierarchy, 
in addition to the space of domains with a certain symmetry
(reflection-symmetric or doubly reflection-symmetric), 
it is necessary to introduce an additional functional parameter, 
which, in the electrostatic interpretation, represents the function of the background charge density $\sigma (z)>0$. 
(In the earliest works on this subject, 
the charge distribution was considered uniform, 
$\sigma (z)=1$, which corresponds 
to a particular solution to the hierarchy.)
In the case of domains that are symmetric 
with respect to reflections, 
the function $\sigma$ must possess the corresponding symmetry:
$\sigma (z)=\sigma (\bar z)$ or $\sigma (z)=-\sigma (\bar z)$.
A reflection-symmetric domain (RS domain) equipped with symmetric 
or anti-symmetric function $\sigma$ was referred to as 
$\mbox{RS}^+$ or $\mbox{RS}^-$ domain in the main text. 
Conformal mappings of RS domains in these two cases 
are governed by different hierarchies: the large BKP in the former
case and KP in the latter (both with zero dispersion).
In the main text, they were considered separately in Sections 
\ref{section:RS+} and \ref{section:RS-}.

However, one cannot help but notice a parallelism 
in the consideration of these two cases 
that is not immediately obvious, 
and this is all the more surprising 
given that the corresponding integrable 
hierarchies have virtually nothing in common 
and are described in different ways.
Indeed, all the formulas from Section
\ref{section:RS+} have their counterparts 
in Section \ref{section:RS-}, which are obtained 
simply by replacing the $+$ index with the $–$ index, 
and therefore they could be written 
in a unified form as a single formula using the index $\pm$.
We did not do this in order to write the 
formulas in a more readable form, and also taking 
into account the existing subtle differences 
such as the difference between domains
with a smooth boundary in the case of $\mbox{RS}^+$
and domains with two corner points on the real axis
in the case of $\mbox{RS}^-$ (``fat slits'').
However, here, in the conclusion, to emphasize 
the aforementioned parallelism, 
we have compiled the main formulas from Sections
\ref{section:RS+} and \ref{section:RS-}
below and presented them in a unified form.

Here is a short summary of the main formulas in the unified 
notation.
\begin{itemize}
\item[--] The bare Green functions:
\beq\label{c1}
G_0^{\pm}(z, \zeta )=\log \bigl |z^{-1}-\zeta^{-1}\bigr |\pm
\log \bigl |z^{-1}-\bar \zeta^{-1}\bigr |
\eeq
\item[--]
The Green functions associated with an RS domain ${\sf D}$:
\beq\label{c2}
G^{\pm}(z, \zeta )=G(z, \zeta )\pm G(z, \bar \zeta ),
\eeq
where $G(z, \zeta )$ is the Green function of the Dirichlet
boundary value problem for Laplace operator in $\CC \setminus {\sf D}$.
\item[--]
The ``free energy functionals'':
\beq\label{c3}
F^{\pm}=\mp \, \frac{1}{\pi^2}\int_{\sf B}\!\int_{\sf B}
G_0^{\pm}(z, \zeta )\sigma (z)\sigma (\zeta )\, d^2z d^2 \zeta ,
\eeq
where 
$$
\begin{array}{l}
F^+=F^{\rm B}, \;\; \mbox{the $F$-function of the
dispersionless large BKP hierarchy}, 
\\ \\
F^-=F^{\rm KP}, \;\; \mbox{the $F$-function of the
dispersionless KP hierarchy}.
\end{array}
$$
\item[--] 
Let $\nabla (z)$ be the differential operator
$$
\nabla (z)=\p_{t_0} +\sum_{k\geq 1}\frac{z^{-k}}{k}\, \p_{s_k}
$$
acting on functions of real variables $t_0, s_1, s_2, \ldots $,
then the operators $\nabla^{\pm}(z)$ are:
\beq\label{c4}
\nabla^{\pm}(z)=\left \{
\begin{array}{l}
{\rm Re}\, \nabla (z), \quad \mbox{$s_k=t_k$ defined in (\ref{a6a})}
\\ \\
{\rm Im}\, \nabla (z), \quad \mbox{$s_k=T_k$ defined in (\ref{Tk})}.
\end{array}
\right.
\eeq
\item[--] 
The formulas for the Green functions $G^{\pm}$ through $F^{\pm}$:
\beq\label{c5}
G^{\pm}(z, \zeta )=G_0^{\pm}(z, \zeta )\pm 2 \nabla^{\pm}(z)
\nabla^{\pm}(\zeta )F^{\pm}.
\eeq
\end{itemize}

At last, let us discuss possible directions of future work.

A natural continuation 
of the present work would be to attempt 
to apply similar methods to the consideration
of domains that are 
symmetric under reflection with respect to a circle,
i.e., in the case of the unit circle, 
under the inversion $z\mapsto 1/\bar z$. 
At present, it is difficult to say whether this will 
make it possible to introduce any new integrated 
hierarchies that are deformations of BKP and KP, 
or whether it will yield nothing new, 
as it will boil down to cases that have 
already been studied through some change of variables.

Another interesting direction of thoughts is to rethink 
the results obtained here by looking at them 
from the perspective of the theory of random matrices and
$\beta$-ensembles.
As is well known \cite{Z03,TBAZW05,Z06}, the correspondence 
``conformal mappings/dispersionless Toda hierarchy''
established in \cite{MWWZ00,WZ00}
can be regarded as an $N\to \infty$ limit of the 
model of normal random matrices.
From this point of view, the integrable properties 
of conformal mappings are inherited from those 
of the random matrix model, which at finite $N$ is described
by the full-fledged 2D Toda hierarchy with a nonzero dispersion.
The representation of partition functions of 
canonical and grand canonical ensembles of random matrices 
and $\beta$-ensembles as tau-functions of 
integrable hierarchies has also been discussed 
repeatedly in the literature from various perspectives (see, e.g 
\cite{LS00,Z10}).
It would be interesting to interpret 
the results of this work in a similar way.
We hope to address this issue elsewhere.

\section*{Acknowledgments}
\addcontentsline{toc}{section}{Acknowledgments}

I thank A. Savchenko for discussions and help with figures.
This article is an output of the research project 
(HSE-BR-2025-059) implemented as a part of the 
Basic Research Program at the National Research University 
Higher School of Economics (HSE University).

\end{document}